\documentclass[reprint,superscriptaddress,longbibliography,aps,prb,table]{revtex4-2}

\usepackage[english]{babel}
\usepackage{amsmath,amsthm,amssymb,bbm,amsfonts,graphicx,framed,mathtools,dsfont}
\usepackage{url}
\usepackage{enumerate}
\usepackage{mathrsfs}
\usepackage[colorlinks=true, allcolors=blue]{hyperref}
\usepackage[utf8]{inputenc}
\usepackage{graphicx}
\usepackage{float}
\usepackage{booktabs} 
\usepackage{multirow}
\usepackage[T1]{fontenc}
\usepackage{lmodern}

\begin{document}

\title{Effective $k \cdot p$ Theory for Hexagonal SiGe from First Principles}

\author{Yetkin Pulcu}
\affiliation{Department of Physics and IQST, University of Konstanz, 78457 Konstanz, Germany}
\author{J{\'a}nos Koltai}
  \affiliation{Department of Biological Physics, E\"otv\"os Lor\'and University, Budapest, Hungary}
\author{Andor Korm{\'a}nyos}
  \affiliation{Department of Physics of Complex Systems, E\"otv\"os Lor\'and University, Budapest, Hungary}
\author{Guido Burkard}
\affiliation{Department of Physics and IQST, University of Konstanz, 78457 Konstanz, Germany}

\date{\today}

\begin{abstract}
We develop a symmetry-adapted $\mathbf{k}\cdot\mathbf{p}$ theory for Ge-rich hexagonal SiGe alloys, parametrized by configuration-averaged band gaps, effective masses, and optical oscillator strengths obtained from first-principles calculations. Explicitly incorporating optical matrix elements resolves the parameter ambiguity between first-order interband coupling and remote-band curvature contributions. The model captures the nearly three orders of magnitude reduction in the calculated room-temperature radiative lifetime upon Si alloying, as well as confinement-induced shifts of optical transitions in SiGe quantum wells. We further examine the band-edge spin response and show that circularly polarized excitation of the fundamental $\Gamma$-point transition produces an initial electron spin polarization exceeding 95\% across all compositions studied, confirming that the enhanced optical activity preserves nearly complete spin selectivity. Microscopic calculations also reveal a strongly anisotropic Zeeman effect, with the longitudinal hole $g$-factor magnitude decreasing from approximately 21.0 in pristine 2H-Ge to 3.8 at $x_{\mathrm{Si}} = 0.375$. These results provide a compact framework connecting alloy composition, carrier confinement, optical spin initialization, and carrier $g$-factors in hexagonal group-IV heterostructures.
\end{abstract}

\maketitle

\section{Introduction}

Hexagonal (2H) Si$_{1-x}$Ge$_{x}$ has emerged as a promising material platform to integrate optical functionality with Si-based electronics~\cite{Hauge2017,Fadaly2020,VanTilburg2024}. Although the stable cubic phases of Si and Ge possess indirect band gaps, the  lonsdaleite structure folds low-lying conduction-band states onto the center of the Brillouin zone (BZ) and produces a direct fundamental gap in Ge rich compositions~\cite{Rodl2019,Cartoixa2017}. Direct band gap emission has been experimentally demonstrated in hexagonal Ge and SiGe nanowires, and first-principles calculations indicate that alloy-induced symmetry reduction can substantially enhance transition that remains weak in pure 2H-Ge~\cite{Fadaly2020,Borlido2021,Belabbes2022Optical}. These developments motivate continuum descriptions suitable for modeling carrier confinement, optical selection rules, and heterostructures over experimentally relevant length scales~\cite{Peeters2024}. Multiband  $\mathbf{k}\cdot\mathbf{p}$ theory is well suited to this task because it retains the relevant band-edge states while perturbatively incorporating their coupling to more remote bands~\cite{LuttingerKohn1955,Kane1957,ChuangChang1996,Voon2009}. A multiband Hamiltonian has recently been established for for bulk 2H-Ge~\cite{Pulcu2024} and applied to hole spin states in 2H-Ge nanowires~\cite{Das2026}, but its extension to a random alloy requires additional considerations. In particular, because of the  expected optoelectronic functionality of 2H-Si$_{1-x}$Ge$_{x}$, a useful alloy Hamiltonian should describe not only composition-dependent band gaps and effective masses $m^*$, but also the optical momentum matrix elements that determine oscillator strengths and contribute to the band curvature.

Several strategies have been used to determine the parameters of $\mathbf{k}\cdot\mathbf{p}$ Hamiltonians. For most semiconductors, parameters are commonly extracted from experimental band gaps, cyclotron masses, Zeeman splittings, and optical measurements~\cite{Roth1959,Vurgaftman2001}. Alloy parameters are then frequently generated by linear interpolation between the materials, often within the virtual-crystal approximation (VCA) and with bowing corrections introduced for selected quantities~\cite{Vurgaftman2001,Song2019}. When experimental information is not available, the parameters can instead be optimized against band structures obtained from empirical-pseudopotential, tight-binding, GW quasiparticle, or density functional theory (DFT) calculations~\cite{RiegerVogl1993,Bastos2016,FariaJunior2016,Marquardt2020,Rideau2006}. Recently, several \textit{ab initio} approaches have been developed in which momentum matrix elements are calculated directly from first-principles wave functions and transformed into a $\mathbf{k}\cdot\mathbf{p}$ basis~\cite{Jocic2020,Zhang2023,Cassiano2024}. Atomistic $\mathbf{k}\cdot\mathbf{p}$ formulations provide a further possibility when individual impurities, interfaces, or alloy fluctuations are to be retained explicitly~\cite{PryorPistol2015}. Overall, these approaches have different modelling objectives. In particular, direct \textit{ab initio} procedures produce a Hamiltonian for a single periodic crystal with a fixed point group. However, they cannot directly combine chemically distinct alloy configurations belonging to different symmetry classes into a single macroscopic alloy Hamiltonian.

A related difficulty arises when alloy $\mathbf{k}\cdot\mathbf{p}$ parameters are determined primarily by fitting energy dispersions. Within a truncated model, an effective mass contains contributions from momentum couplings between the explicitly selected states, as well as small corrections from remote bands \cite{Kane1957,Lowdin1951}. A fit to band energies and effective masses constrains the total curvature but does not necessarily determine how that curvature should be divided between contributions from the explicit first-order in $\mathbf{k}$ (optical coupling) and second-order in $\mathbf{k}$ (remote bands). Hence, different parameter sets may reproduce very similar dispersions while yielding different optical matrix elements or quadratic coefficients. In a weakly constrained optimization, deviations in an interband coupling can be compensated for by comparatively large remote band curvatures. Such a parameter set may remain adequate for reproducing the fitted energy bands, but its interpretation and transferability to optical or heterostructure calculations can become less certain~\cite{Bastos2016,Foreman1997,Veprek2007}. For 2H-SiGe, the optical coupling is itself a quantity of central interest because
first principles calculations predict that Si alloying enhances the
fundamental optical transition relative to ideal bulk 2H-Ge~\cite{Borlido2021,Borlido2023,Belabbes2022Optical}. Including optical transitions, energies and masses can therefore help restrict the available parameter space without relying on the dispersion alone.

In this work, we develop a symmetry-adapted ${\mathbf{k}\cdot\mathbf{p}}$  Hamiltonian for Ge-rich $2\text{H}\text{-Si}_{1-x}\text{Ge}_x$ with $0 \le x_{\text{Si}}=1-x  \le 0.375$, within an effective $C_{3v}$ framework that incorporates these optical and curvature constraints directly from first-principles calculations (Secs.~\ref{sec:theory} and \ref{subsec:hamiltonian_param}). Matching the configuration-averaged band gaps, effective masses, and transverse optical oscillator strengths allows us to separate the first-order interband momentum coupling from the second-order remote-band curvature terms. As we show in Sec.~\ref{subsec:result}, the resulting model captures both the bulk dispersions and the nearly three-orders-of-magnitude reduction in the room-temperature radiative lifetime across the alloy series
found in earlier DFT computations \cite{Borlido2021}, while remaining compact enough for heterostructure modeling. Using Burt-Foreman operator ordering, we calculate carrier confinement in hexagonal $\text{Ge}/\text{Si}_{0.20}\text{Ge}_{0.80}$ and $\text{Si}_{0.10}\text{Ge}_{0.90}/\text{Si}_{0.30}\text{Ge}_{0.70}$ quantum wells and compare the resulting transition shifts with recent photoluminescence measurements \cite{Peeters2024}. Finally, in Sec.~\ref{sec:properties}, we investigate the microscopic spin and Zeeman responses at the $\Gamma$ point, showing that circularly polarized excitation yields an initial electron spin polarization exceeding $95\%$ across all studied compositions, while the carrier $g$-factors exhibit strong anisotropy and a strong composition dependence.

\section{Theoretical Methods}
\label{sec:theory}
We first summarize the two essential theories to build a symmetry-adapted $\mathbf{k}\cdot\mathbf{p}$  Hamiltonian for the 2H-Si$_{1-x}$Ge$_{x}$ alloys. As a starting point, we discuss the first-principles calculations in detail, and then turn our attention to the construction of a $\mathbf{k}\cdot\mathbf{p}$ Hamiltonian that describes the observables of the system.

\subsection{DFT Calculations}
In this work, DFT calculations are carried out by using the Vienna \textit{ab initio} simulation package (VASP) with a
plane-wave basis set employed within the framework of the
projector augmented-wave method~\cite{HohenbergKohn1964,KohnSham1965,Kresse1996,Blochl1994,KresseJoubert1999}. Although different cell shapes are used in this work, we use the same parameter set to optimize the geometry. DFT calculations were carried out using the Perdew-Burke-Ernzerhof exchange-correlation functional revised for solids (PBEsol)~\cite{Perdew2008} with a plane-wave cutoff energy of 500~eV. The Brillouin zone was sampled using a $\Gamma$-centered $k$-point grid with a density equivalent to a $12 \times 12 \times 6$ mesh for the primitive 2H unit cell across all supercell configurations. The shallow $\mathrm{Ge}\ 3d$ semicore electrons were used as valence electrons for better accuracy. Both ionic positions and lattice vectors were fully relaxed until the residual forces on each atom dropped below $10^{-3}$~eV/\AA{}.

After optimizing the structure, electronic band structures were calculated using the Tran--Blaha modified Becke-Johnson potential combined with the local-density approximation (mBJLDA), taking spin-orbit coupling (SOC) into account~\cite{BeckeJohnson2006,TranBlaha2009}. mBJLDA has been shown to produce electronic band structures with an accuracy comparable to that of more computationally demanding hybrid functionals, such as HSE06~\cite{Rodl2019,Heyd2003,Krukau2006}. The momentum matrix elements governing interband optical transitions were determined within the independent-particle picture directly from the mBJLDA electronic states~\cite{Gajdos2006,Zhang2023}. As shown previously for related hexagonal alloys, this approach adequately accounts for the polarization-dependent transition probabilities and optical selection rules~\cite{Borlido2021,Borlido2023}. For supercells, in order to unfold the band structure to the hexagonal lattice BZ, we used the method implemented in the \textsc{vaspkit} code~\cite{Wang2021VASPKIT,PopescuZunger2012}.

\begin{figure}
    \includegraphics[width=0.5\textwidth]{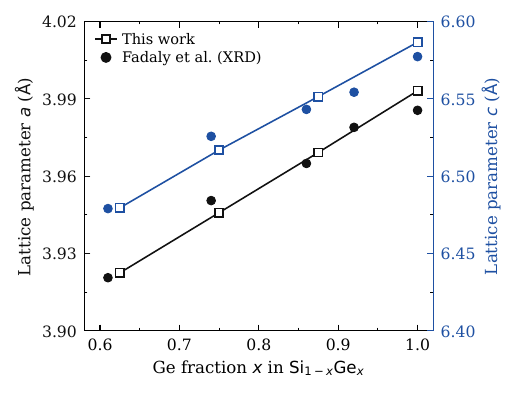} 
      \caption{Basal ($a$, left axis, black) and axial ($c$, right axis, blue) lattice parameters of hexagonal $\mathrm{Si}_{1-x}\mathrm{Ge}_x$ alloys as a function of Ge fraction $x$. Configuration-averaged values obtained from PBEsol structural relaxations (open squares with solid lines as guides to the eye) are compared directly with experimental room-temperature x-ray diffraction measurements reported by Fadaly \textit{et al.}~\cite{Fadaly2020} (filled circles).}
    \label{fig:lattice_params}
\end{figure}

To simulate the random SiGe alloy while preserving periodic boundary conditions for the DFT calculations, we employ the method of supercells (see Sec.~\ref{sec:Ham}).
Following the eight-atom supercell construction of Ref.~\cite{Borlido2021}, we create fixed-stoichiometry ensembles at $x_{\mathrm{Si}}=0.125$, $0.250$, and $0.375$, rather than a strict-regular-solution binomial average. Symmetry-inequivalent configurations from the axial, basal, and tilted cells are averaged with the multiplicities specified in Sec.~S1 of
the Supplemental Material~\cite{supplementary}, providing microscopic constraints for the effective $\Gamma$-point $\mathbf{k}\cdot\mathbf{p}$ Hamiltonian. As a structural benchmark, Fig.~\ref{fig:lattice_params} compares the PBEsol-relaxed lattice parameters with the experimental values determined from x-ray diffraction by Fadaly \textit{et al.}~\cite{Fadaly2020}. Both the in-plane lattice parameter $a$ and the out-of-plane parameter $c$ scale nearly linearly with Ge content, closely reproducing the measured compositional trends with only minor deviations in their absolute magnitudes. This quantitative agreement validates the relaxed structural models employed for the subsequent electronic-structure calculations.

\begin{figure}
    \includegraphics[width=0.5\textwidth]{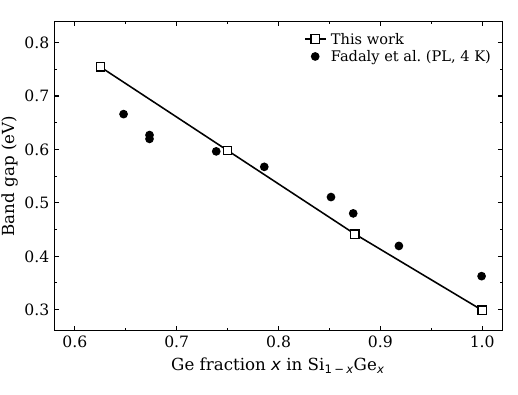} 
      \caption{Calculated direct band gap at $\Gamma$ for hexagonal $\mathrm{Si}_{1-x}\mathrm{Ge}_x$ (open squares; solid line guides the eye) compared with experimental 4~K PL peak energies from Fadaly \textit{et al.}~\cite{Fadaly2020} (filled circles) as a function of Ge fraction $x$.}
    \label{fig:gap}
\end{figure}

In Fig.~\ref{fig:gap}, the direct band gaps at $\Gamma$ are compared against the 4~K photoluminescence (PL) peak energies from Fadaly \textit{et al.}~\cite{Fadaly2020}. Here, the calculated energies are configuration-averaged over eight-atom supercells of different cell geometries, as detailed in Sec.~\ref{sec:Ham} and the Supplemental Material~\cite{supplementary}. Calculated with {mBJLDA+SOC}, the band gap ranges from $0.2986$~eV in pristine 2H-Ge to $0.7547$~eV at $x_{\mathrm{Si}} = 0.375$, reproducing the experimentally observed blueshift~\cite{Fadaly2020}. In general, the calculated direct gaps closely follow the experimental PL energies throughout the alloy composition range studied, exhibiting moderate deviations on the Ge rich part and at higher Si concentrations, which is also observed in other first-principles studies~\cite{Rodl2019,Borlido2021}.

\subsection{$\mathbf{k}\cdot\mathbf{p}$ Method}
The $\mathbf{k}\cdot\mathbf{p}$ method provides a systematic description of the electronic band structure near the selected high-symmetry point in the BZ~\cite{LuttingerKohn1955,Kane1957}. The core idea is to use the electronic states at that  high symmetry point as a basis for describing the neighboring states. In our work, this description is developed around the $\Gamma$ point, where the relevant conduction and valence band states of 2H-SiGe are located. We first introduce the formalism for an individual periodic configuration, then its connection to the symmetry adapted and configurationally averaged alloy model is discussed subsequently.

Assuming a single particle in a periodic crystal and using Bloch's theorem, the eigenstates $\Psi_{n\mathbf{k}}(\mathbf{r})$ of the Schr\"odinger equation  can be expressed as the cell periodic part $u_{n\mathbf{k}}(\mathbf{r})$, using the expression  $\Psi_{n\mathbf{k}}(\mathbf{r}) = e^{i\mathbf{k}\cdot\mathbf{r}} u_{n\mathbf{k}}(\mathbf{r})$  where $n$ is the band index and $\mathbf{k}$ is the wave vector. With this, the Schr\"odinger equation becomes 
\begin{equation}
\left[
\hat{H}_0
+ \frac{\hbar^2 k^2}{2m_0}
+ \frac{\hbar}{m_0} \mathbf{k} \cdot \hat{\boldsymbol{\pi}}
\right]
u_{n\mathbf{k}}(\mathbf{r})
=
E_n(\mathbf{k}) u_{n\mathbf{k}}(\mathbf{r}),
\label{eq:kp_schrodinger}
\end{equation}
where $\hat{H}_0$ denotes the k independent unperturbed Hamiltonian, and $E_n(\mathbf{k})$ is the energy of band $n$ at wave vector $\mathbf{k}$. Taking into account the cell-periodic function $u_{n\mathbf{k}}(\mathbf{r})$, the effective Hamiltonian divides into two parts which are the dispersion of free-electrons $\hbar^2k^2/(2m_0)$ along with the term $\mathbf{k}\cdot\hat{\boldsymbol{\pi}}$ that governs the interband coupling and includes the spin-orbit interaction, where $m_0$ is the mass of free electrons and $\hat{\boldsymbol{\pi}}=\hat{\mathbf p} +(\hat{\mathbf S}\times\nabla V)/(2m_0c^2)$ is the generalized momentum
operator, with electron spin $\hat{\mathbf S}$ and crystal potential $V$~\cite{Zhang2023}. Hence, using the cell-periodic function $u_{n\mathbf{k}}(\mathbf{r})$ transforms the original Schrodinger equation into a $\mathbf{k}$-dependent eigenvalue problem.

In conventional alloy parametrizations, the $\mathbf{k}\cdot\mathbf{p}$ Hamiltonian is constructed with the symmetry of the bulk parent crystal, sometimes with the addition of some symmetry breaking terms, and alloying is represented through composition-dependent band parameters~\cite{Rideau2006,Scharoch2021,Li2020SiGeSn}. The selected band edge states form the subspace A, while remote states in subspace B contribute through Löwdin partitioning~\cite{Lowdin1951}. This procedure determines the allowed linear and quadratic terms, whose coefficients are subsequently fitted or interpolated. Fitting the dispersion alone can leave interband momentum matrix elements which determine optical transition strengths poorly constrained.
This can be especially problematic for Ge-based 2H alloys, because first principles calculations indicate~\cite{Borlido2021,Belabbes2022Lineup,Borlido2023} that the the intrinsically weak optical transition between the valence-band maximum (VBM) and the conduction-band minimum (CBM) in pristine 2H-Ge can be drastically enhanced through symmetry breaking induced by alloying with other group-IV elements. Our aim is to develop an effective $\mathbf{k}\cdot\mathbf{p}$ Hamiltonian where the material dependent parameters are determined from \textit{ab initio} calculations and which can simultaneously account for the band dispersion and the interband optical transitions between the VB and the CB.


\section{Symmetry adapted effective alloy Hamiltonian}
\label{sec:Ham}


In order to capture the alloy properties,  we adopt the supercell approach of Refs.~\cite{Borlido2021,Borlido2023}. We employ an axial $1 \times 1 \times 2$ supercell together with two non-hexagonal eight-atom supercells (basal and tilted), all derived from the four-atom hexagonal parent cell using the \textsc{genstr} tool of the Alloy Theoretic Automated Toolkit (ATAT)\cite{vandewalle2002atat}, see the Supplemental Material~\cite{supplementary}. As already found in Ref.~\cite{Borlido2021},  the atomic arrangements in 2H-SiGe can modify the band-edge wave functions and the  optical coupling between the VB and the CB. In particular, some 2H-SiGe supercells remain nearly optically dark like pristine 2H-Ge, whereas others exhibit substantially stronger transitions~\cite{Borlido2021,Belabbes2022Optical}. Similar variations dependent on the atomic configuration appear even in larger special quasirandom structure (SQS) supercells of 2H-GeSn~\cite{Pulcu2026GeSn}. Hence, one of the main tasks is to capture this configuration dependence in the effective alloy $\mathbf{k}\cdot\mathbf{p}$ Hamiltonian.

An important step to develop a   $\mathbf{k}\cdot\mathbf{p}$ theory  is to consider the underlying symmetry of the system, since this restricts the number of non-zero matrix elements and eventually the form of the  $\mathbf{k}\cdot\mathbf{p}$ Hamiltonian. Since alloying breaks the symmetry of the parent material, it is not a priori clear which symmetry group should be used to construct the alloy $\mathbf{k}\cdot\mathbf{p}$ Hamiltonian. Considering, e.g., the $\mathrm{Si}_{0.25}\mathrm{Ge}_{0.75}$ alloy, substituting two Si atoms into the eight-atom $1\times 1\times 2$ axial supercell produces six symmetry-inequivalent configurations, each having either $C_{3v}$, $D_{3h}$, or $D_{3d}$ point-group symmetry, while for $x_{\mathrm{Si}} = 1/8$ and $x_{\mathrm{Si}} = 3/8$ all axial configurations belong to the $C_{3v}$ point group. In contrast, individual basal and tilted supercells have lower local symmetry ($C_s$ or $C_1$)~\cite{supplementary} because their cell shapes break the $120^\circ$ rotation about the $\mathbf{c}$ axis, although their unfolded band structures retain the same direct band-edge character at $\Gamma$ (Fig.~S2 of Ref.~\cite{supplementary}). All three supercell shapes enter the configurational averages in Sec.~\ref{subsec:hamiltonian_param}.


There are two main considerations that motivate our choice of  the $C_{3v}$ point group as a basis to develop the $\mathbf{k}\cdot\mathbf{p}$ theory for SiGe alloys. Firstly,  polarization resolved measurements on hexagonal SiGe nanowires observe stronger emission for $\mathbf{E}\perp\mathbf{c}$, although a finite $\mathbf{E}\parallel\mathbf{c}$ component is also detected in the far field~\cite{vanTilburg2023}. This resembles the polarization dependent selection rules for pure 2H-Ge and indicates that the alloy does retain some symmetry of the parent material. Secondly,  a $\mathbf{k}\cdot\mathbf{p}$ theory is probably most useful if its form is  restrained by some symmetries so that one does not need to employ  many additional material parameters which would be needed in the case of  a low-symmetry group. Note that $C_{3v}$ is a subgroup of both $D_{3d}$ and $D_{3h}$ of the axial  SiGe supercells, as well as $D_{6h}$ of pristine 2H-Ge. In this sense it can  provide  a common framework for the effective parameterization of hexagonal Si$_{1-x}$Ge$_x$.  It retains a threefold rotation symmetry about the hexagonal axis of the parent material 2H-Ge, and three vertical mirror planes.

\begin{figure}
    \includegraphics[width=0.5\textwidth]{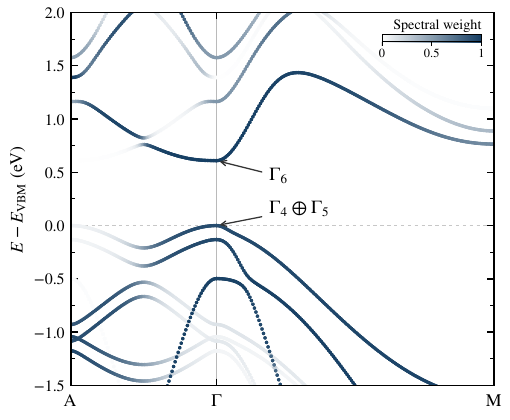} 
      \caption{Unfolded band structure of a representative $x_{\rm Si}=25\%$ configuration of 2H-SiGe with $C_{3v}$ symmetry obtained from an 8-atom supercell, including spin--orbit coupling. The color scale indicates the unfolded spectral weight, and energies are referenced to the valence-band maximum ($E_{\mathrm{VBM}}$). The lowest conduction-band and highest valence-band states at $\Gamma$ transform according to the $\Gamma_6$ and $\Gamma_4 \oplus \Gamma_5$ double-group irreducible representations, respectively.}
    \label{fig:irrep_fig}
\end{figure}

Regarding the observed polarization selection rules, in order to check that the $C_{3v}$ point group is a suitable choice for the $\mathbf{k}\cdot\mathbf{p}$ theory of 2H-SiGe alloys, we investigate the irreducible representations of the VBM and CBM at $\Gamma$ using the IrRep tool~\cite{Iraola2022}. Figure~\ref{fig:irrep_fig} shows the unfolded band structure of a representative $C_{3v}$ alloy configuration, with irreducible representations of the VBM and CBM at the $\Gamma$ point indicated.
Within the $C_{3v}$ description, the VBM transforms as $\Gamma_4 \oplus \Gamma_5$, and the CBM as $\Gamma_6$, using the convention from Ref.~\cite{Elcoro2017}. The conjugate one-dimensional representations $\Gamma_4$ and $\Gamma_5$ together form a Kramers pair under time reversal, while $\Gamma_6$ is two dimensional. 
These states define the four-state basis used in the simplified, $4\times4$ effective Hamiltonian discussed here (see Appendix A for an extended, $8\times 8$ model).  

These irreducible representations dictate the polarization selection rules of the fundamental transition at $\Gamma$. Under the $C_{3v}$ double group, the out-of-plane ($\parallel$) and in-plane ($\perp$) generalized momentum components transform as $\hat{\pi}_z \sim A_1$ and $(\hat{\pi}_x, \hat{\pi}_y) \sim E$, respectively. Hence, the direct product becomes,
\begin{equation}
\Gamma_6 \otimes (\Gamma_4 \oplus \Gamma_5) = E \oplus E,
\label{eq:selection}
\end{equation}
which contains $E$ but not $A_1$, implying that the $\Gamma$-point transition is dipole-allowed only for light polarized perpendicular to the hexagonal axis ($\mathbf{E} \perp \mathbf{c}$), while the parallel component ($\mathbf{E} \parallel \mathbf{c}$) is forbidden by symmetry. 
The choice of $C_{3v}$ is therefore consistent with the experimentally observed polarization selection rule.

Selection rules, however, can only determine whether a transition is allowed; they cannot distinguish weak from strong transitions. Therefore, choosing the $C_{3v}$ group is the first step in creating a physically sound $\mathbf{k}\cdot\mathbf{p}$ theory, but the magnitude of the transition must be accompanied either by first-principles calculations or by PL measurements. 
As already mentioned, DFT calculations indicate \cite{Borlido2021,supplementary} that two $C_{3v}$ supercell configurations of
$\mathrm{Si}_{0.25}\mathrm{Ge}_{0.75}$ can exhibit substantially
different strengths of the fundamental optical transition, despite sharing the same symmetry.  
We therefore construct an effective alloy Hamiltonian from configuration-averaged physical observables, as described in Sec.~\ref{subsec:hamiltonian_param}.

\subsection{Hamiltonian construction and parametrization}
\label{subsec:hamiltonian_param}

Symmetry adapted $\mathbf{k}\cdot\mathbf{p}$ Hamiltonians have previously been constructed from DFT  band structure calculations and wavefunctions 
for ordered crystals~\cite{Jocic2020,Zhang2023,Cassiano2024}. 
We now extend this methodology such that we can use it to parametrize effective alloy $\mathbf{k}\cdot\mathbf{p}$ Hamiltonians~\cite{supplementary}.
We use the \textsc{vasp2kp} code \cite{Zhang2023} for two purposes. Firstly, to obtain the general form of the  $\mathbf{k}\cdot\mathbf{p}$ Hamiltonian in a given subspace spanned by chosen eigenstates. A $4\times 4$ model corresponding to the VB and the CB is  shown in  Eq.~(\ref{eq:Ham}),  and an $8\times 8$ model is presented in Appendix~\ref{appx:8band}. In the obtained $\mathbf{k}\cdot\mathbf{p}$ Hamiltonians,  remote-band contributions are taken into account via Löwdin perturbation theory and we keep terms  up to second order in $\mathbf{k}$.
Secondly, we use \textsc{vasp2kp} to extract momentum  matrix elements for each supercell calculation directly from the wavefunctions obtained from DFT. 
However, we do not simply average the matrix elements 
produced by \textsc{vasp2kp}, because they may depend on phase factors coming from the DFT wavefunction.  Instead, 
the  parameters of the effective alloy Hamiltonian are obtained from an averaging and fitting  procedure explained in the following.

For each concentration $x_{Si}$, we calculate:

(i) \textit{The configuration-averaged direct band gap},
\begin{equation}
\label{eq:constraint1}
E_g^{\mathrm{eff}} = \sum_i w_i E_g^{(i)},
\end{equation}
between the selected valence and conduction band pairs at $\Gamma$, with the valence-band maximum chosen as the energy reference. The normalized weights $w_i$ ($\sum_i w_i = 1$) are obtained by multiplying the supercell orientation count ($1$ for axial, $3$ for basal or tilted) by the number of symmetry-equivalent Si placements within each supercell shape, see the Supplemental Material~\cite{supplementary}.

(ii) 
\textit{The magnitude of the linear VBM-CBM coupling}
\begin{equation}
P = \sqrt{\frac{\hbar^2}{2m_0} E_g^{\mathrm{eff}} f_\perp^{\mathrm{eff}}},
\label{eq:strength}
\end{equation}
which is determined by the configuration-averaged transverse oscillator strength,
\begin{equation}
f_\perp^{\mathrm{eff}} = \sum_i w_i f_\perp^{(i)}.
\end{equation}
For each supercell and atomic configuration, $f_\perp^{(i)}$ is obtained from the squared DFT optical matrix elements, averaged over the two transverse polarization directions and initial valence states, summed over the final conduction states, and normalized by the corresponding transition energy: \begin{equation}
f_\perp^{(i)} = \frac{1}{2 m_0 E_g^{(i)}} \sum_{\alpha=1,2} \sum_{a,b=1,2}
\left| \langle u_{c,a}^{(i)} | \hat{\mathbf{e}}_\alpha^{(i)} \cdot \hat{\boldsymbol{\pi}} | u_{v,b}^{(i)} \rangle \right|^2 ,
\end{equation}
where $\hat{\mathbf{e}}_{1,2}^{(i)} \perp \mathbf{c}_i$ are two orthogonal unit vectors in the basal plane.  Therefore, the averaging is performed directly on the transition probabilities rather than the phase-sensitive matrix elements.

(iii) \textit{Band curvatures and effective masses.} The inverse effective masses are determined by the configuration-averaged band curvatures,
\begin{equation}
\label{eq:effective_mass}
\frac{1}{m_{b,d}^{\mathrm{eff}}} = \sum_i w_i \frac{1}{m_{b,d}^{(i)}}, \qquad b = e, h, \quad d = \perp, \parallel,
\end{equation}
where electron and hole masses are defined as positive quantities. The effective masses are therefore obtained after averaging the curvatures, rather than by averaging the masses directly. The curvatures are obtained by fitting the $\tilde{E}_{n}^{(i)}(\mathbf{k})$ unfolded supercell bands. The supercell band structure was unfolded  onto the four-atom 2H primitive cell.


In the basis specified in Sec.~S2 of the Supplemental Material~\cite{supplementary}, the effective alloy $\mathbf{k}\cdot\mathbf{p}$ Hamiltonian $H(\mathbf{k},x_{\mathrm{Si}})$ for the VB and CB reads
\begin{equation}
\label{eq:Ham}
\begin{pmatrix}
\varepsilon_v(\mathbf{k},x_{\mathrm{Si}})
& -i r_v(x_{\mathrm{Si}})k_z
& P(x_{\mathrm{Si}})k_- & 0 \\
i r_v(x_{\mathrm{Si}})k_z
& \varepsilon_v(\mathbf{k},x_{\mathrm{Si}})
& 0 & P(x_{\mathrm{Si}})k_+ \\
P(x_{\mathrm{Si}})k_+ & 0
& \varepsilon_c(\mathbf{k},x_{\mathrm{Si}})
& r_c(x_{\mathrm{Si}})k_- \\
0 & P(x_{\mathrm{Si}})k_-
& r_c(x_{\mathrm{Si}})k_+
& \varepsilon_c(\mathbf{k},x_{\mathrm{Si}})
\end{pmatrix}.
\end{equation}
%
Here $k_\pm=k_x\pm i k_y$, the coefficients $r_v(x_{\mathrm{Si}})$ and
$r_c(x_{\mathrm{Si}})$ give the strength of the linear-in-$k$ intraband SOC and the term $\sim P(x_{Si})$ describes the coupling between the VB and the CB.
The diagonal terms describe the valence and conduction band dispersion relations,
\begin{equation}
\begin{aligned}
\varepsilon_v(\mathbf{k},x_{\mathrm{Si}})
&= A_{v\perp}(x_{\mathrm{Si}})k_\perp^2 + A_{v\parallel}(x_{\mathrm{Si}})k_z^2, \\
\varepsilon_c(\mathbf{k},x_{\mathrm{Si}})
&= E_g(x_{\mathrm{Si}}) + A_{c\perp}(x_{\mathrm{Si}})k_\perp^2 + A_{c\parallel}(x_{\mathrm{Si}})k_z^2,
\end{aligned}
\end{equation}
where $k_\perp^2 = k_x^2 + k_y^2$. Here, $E_g$ is the direct gap at $\Gamma$, and the VBM is chosen as the energy reference. The coefficients $A_{n\perp}$ and $A_{n\parallel}$ ($n = v, c$) describe the quadratic diagonal terms in the basal plane and along the hexagonal axis, respectively. 
Using second order perturbation theory, one can easily see that the linear-in-$k$ interband coupling
also contributes to the dispersion in the $k_x-k_y$ plane.
Therefore the diagonal coefficients $A_{n\perp}$ and $A_{n\parallel}$ are related to the physical band curvatures by
\begin{equation}
\label{eq:dispersion}
\begin{alignedat}{2}
A_{v\perp} &= \alpha_{v\perp} + \frac{P^2}{E_g}, &\qquad A_{c\perp} &= \alpha_{c\perp} - \frac{P^2}{E_g}, \\
A_{v\parallel} &= \alpha_{v\parallel}, &\qquad A_{c\parallel} &= \alpha_{c\parallel}.
\end{alignedat}
\end{equation}
The curvatures $\alpha_{n\mu}$ are the coefficients of $k_\mu^2$ in the band-edge eigenvalues and satisfy
\begin{equation}
\label{eq:curv}
\alpha_{c\mu} = \frac{\hbar^2}{2m_{e,\mu}}, \qquad \alpha_{v\mu} = -\frac{\hbar^2}{2m_{h,\mu}}, \qquad \mu = \perp, \parallel,
\end{equation}
with positive electron and hole effective masses. 
(The Si concentration $x_{\mathrm{Si}}$ is suppressed in the above formulas for the sake of brevity.) The choice of $C_{3v}$ to define the  alloy Hamiltonian means that the model assumes an isotropic effective mass in the 
$k_x$-$k_y$ plane and allows for linear-in-$k$ intraband  spin splitting. Such linear-in-$k$ intraband splitting for the CB was discussed  for wurtzite 
semiconductors before~\cite{Willantzen-wurtzite, Euges-wurtzite}.

The calculated $E_g^{\rm{eff}}(x_{\mathrm{Si}})$, 
$P(x_{\mathrm{Si}})$ and $1/{m_{b,d}^{\mathrm{eff}}(x_{\mathrm{Si}})}$ values, as described in (i)-(iii) above, parametrize the spin-independent part of $H(\mathbf{k},x_{\mathrm{Si}})$. The coefficients $r_v(x_{\mathrm{Si}})$ and $r_c(x_{\mathrm{Si}})$ are obtained by fitting the dispersion obtained from $H(\mathbf{k},x_{\mathrm{Si}})$ to the configuration averaged unfolded band structure
$\tilde{E}_{n}^{\rm{eff}}(\mathbf{k})=\sum_i w_i \tilde{E}_{n,i}(\mathbf{k})$.

\begin{figure}[t]
  \centering
  \includegraphics[width=\columnwidth, height=0.62\textheight, keepaspectratio]{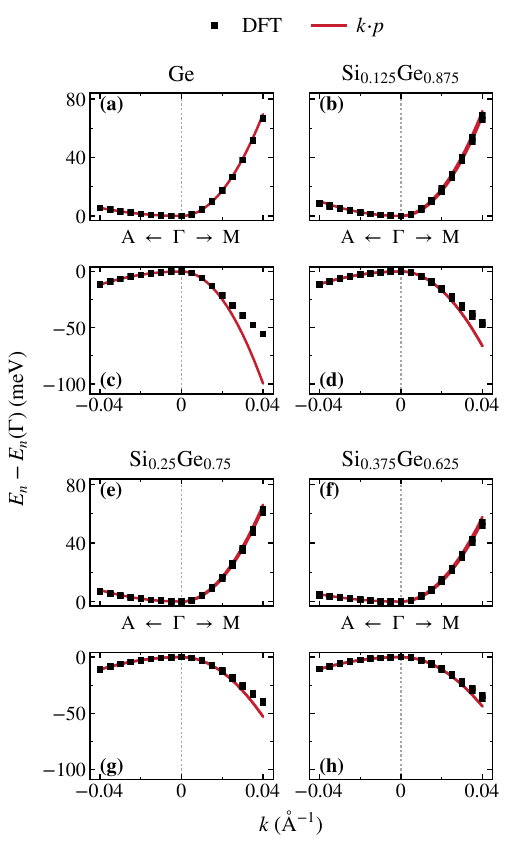}
  \caption{Band dispersions near the $\Gamma$ point along $A \leftarrow \Gamma \rightarrow M$ from DFT (black squares) and the four-band $\mathbf{k}\cdot\mathbf{p}$ model (solid red curves) for (a)--(d) Ge and $\mathrm{Si}_{0.125}\mathrm{Ge}_{0.875}$, and (e)--(h) $\mathrm{Si}_{0.25}\mathrm{Ge}_{0.75}$ and $\mathrm{Si}_{0.375}\mathrm{Ge}_{0.625}$. In each panel pair, the upper panel shows the conduction band and the lower panel shows the highest valence band, referenced to their respective band edges $E_n(\Gamma)$.}
  \label{fig:dft_vs_kp}
\end{figure}

The supercell DFT calculations can provide the  values of the 
material parameters of the effective $\mathbf{k}\cdot\mathbf{p}$ Hamiltonian for $x_{\mathrm{Si}} = 0, 0.125, 0.25$, and $0.375$.
To describe intermediate alloy compositions, the parameters $E_g$, $A_{n\mu}$, and $f_\perp$ 
can be interpolated 
using
\begin{equation}
F(x_{\mathrm{Si}}) = a_0 + a_1 x_{\mathrm{Si}} + a_2 x_{\mathrm{Si}}^2 + a_3 x_{\mathrm{Si}}^3.
\label{eq:poly_fit}
\end{equation}
The fitted polynomial coefficients are summarized in Table~\ref{tab:coefficients}. A linear relation is sufficient for $A_{v\parallel}$, while quadratic expressions describe $E_g$ and $A_{c\perp}$. Cubic terms are retained for $A_{v\perp}$, $A_{c\parallel}$, $f_\perp$, and $r_{v,c}$ to reproduce their reference values accurately. Together with the optical coupling $P(x_{\mathrm{Si}})$ obtained from Eq.~\eqref{eq:strength}, these relations define the effective Hamiltonian across the composition range $0 \le x_{\mathrm{Si}} \le 0.375$.

\begin{table}[b]
\caption{Polynomial coefficients for the composition-dependent parameters in Eq.~(\ref{eq:poly_fit}). Units are $\mathrm{eV}$ for $E_g$, $\mathrm{eV}\,\text{\AA}^{2}$ for $A_{n\mu}$, $\mathrm{eV}\,\text{\AA}$ for $r_v$ and $r_c$, and dimensionless for $f_\perp$. The lower block lists the electron and hole effective masses in units of the free-electron mass $m_0$, obtained from Eqs.~\eqref{eq:dispersion} and~\eqref{eq:curv} using the tabulated coefficients.}
\label{tab:coefficients}
\begin{ruledtabular}
\begin{tabular}{lcccc}
Parameter & $a_0$ & $a_1$ & $a_2$ & $a_3$ \\
\hline
$E_g$             & $0.2986$   & $1.131$    & $0.2337$   & $0$      \\
$A_{v\perp}$      & $-62.26$   & $276.4$    & $-818.7$   & $923.6$  \\
$A_{v\parallel}$  & $-7.290$   & $1.632$    & $0$        & $0$      \\
$A_{c\perp}$      & $43.51$    & $-16.01$   & $-32.34$   & $0$      \\
$A_{c\parallel}$  & $3.476$    & $50.56$    & $-264.9$   & $340.1$  \\
$f_\perp$         & $0.006338$ & $12.48$    & $-45.42$   & $45.46$  \\
$r_v$             & $0$        & $0.03070$ & $-0.1674$ & $0.2771$ \\
$r_c$             & $0$        & $0.8015$   & $-4.427$   & $6.801$  \\
\hline
\hline
\multicolumn{5}{c}{Derived effective masses} \\
$x_{\mathrm{Si}}$ & $0$       & $0.125$   & $0.250$   & $0.375$  \\
\hline
$m_{e,\perp}$     & $0.08752$ & $0.08541$ & $0.09228$ & $0.1070$ \\
$m_{e,\parallel}$ & $1.096$   & $0.6027$  & $0.7817$  & $1.221$  \\
$m_{h,\perp}$     & $0.06117$ & $0.09007$ & $0.1131$  & $0.1376$ \\
$m_{h,\parallel}$ & $0.5226$  & $0.5377$  & $0.5536$  & $0.5705$ \\
\end{tabular}
\end{ruledtabular}
\end{table}

\subsection{Results and validation}
\label{subsec:result}
In this subsection, we examine the bulk electronic and optical properties
described by the effective alloy Hamiltonian in Eq.~(\ref{eq:Ham}), before considering
its application to quantum wells. Figure~\ref{fig:dft_vs_kp} compares the band dispersions obtained from this parameterization with the DFT calculations within $|\mathbf{k}| \le 0.04~\text{\AA}^{-1}$ of $\Gamma$ (up to about $5\%$ of $\Gamma\text{--}M$ and $10\%$ of $\Gamma\text{--}A$). Across all compositions considered, the CBM is accurately captured along both $\Gamma \rightarrow A$ and $\Gamma \rightarrow M$. For the VBM, agreement is similarly close along the axial $\Gamma \rightarrow A$ path, whereas deviations emerge along the basal $\Gamma \rightarrow M$ direction away from the zone center. Consequently, the remaining differences are limited to the finite-$\mathbf{k}$ valence-band dispersion. This limitation of the minimal four-band basis is resolved by extending the Hamiltonian to an eight-band model that explicitly includes VB$-1$ and CB$+1$, as shown in Appendix~\ref{appx:8band}, which accurately reproduces the basal valence-band dispersion and captures the alloy-induced spin splittings along $\Gamma\rightarrow M$.

The averaged effective masses are summarized in the lower block of Table~\ref{tab:coefficients}. At $x_{\mathrm{Si}}=0.25$, one of our $1\times1\times2$ configurations has the same atomic arrangement as the ordered $\mathrm{Si}_{0.25}\mathrm{Ge}_{0.75}$ structure studied by Belabbes \textit{et al.}~\cite{Belabbes2022Optical} and produces axial effective masses in close agreement with their findings. The comparatively larger axial electron mass obtained in our effective alloy model comes from the configurational averaging over the full ensemble. Configurations with flatter conduction bands along the $c$ axis lower the mean curvature, hence increasing the effective mass according to Eq.~\eqref{eq:effective_mass}. In contrast, the axial valence band curvature varies only weakly across configurations, leaving the corresponding hole mass close to the single ordered structure studied in Ref.~\cite{Belabbes2022Optical}

\begin{figure}[h]
    \includegraphics[width=0.5\textwidth]{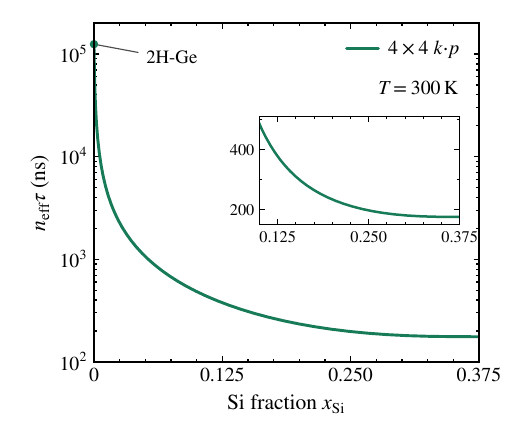} 
\caption{Radiative recombination lifetime, scaled by the effective
refractive index $n_{\mathrm{eff}}$, as a function of Si fraction $x_{\mathrm{Si}}$ at $T = 300$~K, calculated from the four-band $\mathbf{k}\cdot\mathbf{p}$ model. The circle at $x_{\mathrm{Si}} = 0$ marks the value for pristine 2H-Ge. The inset displays the behavior for $x_{\mathrm{Si}} \ge 0.125$ on a linear scale.}
\label{fig:radiative_lifetime}
\end{figure}

\begin{figure}[h]
\includegraphics[width=0.5\textwidth]{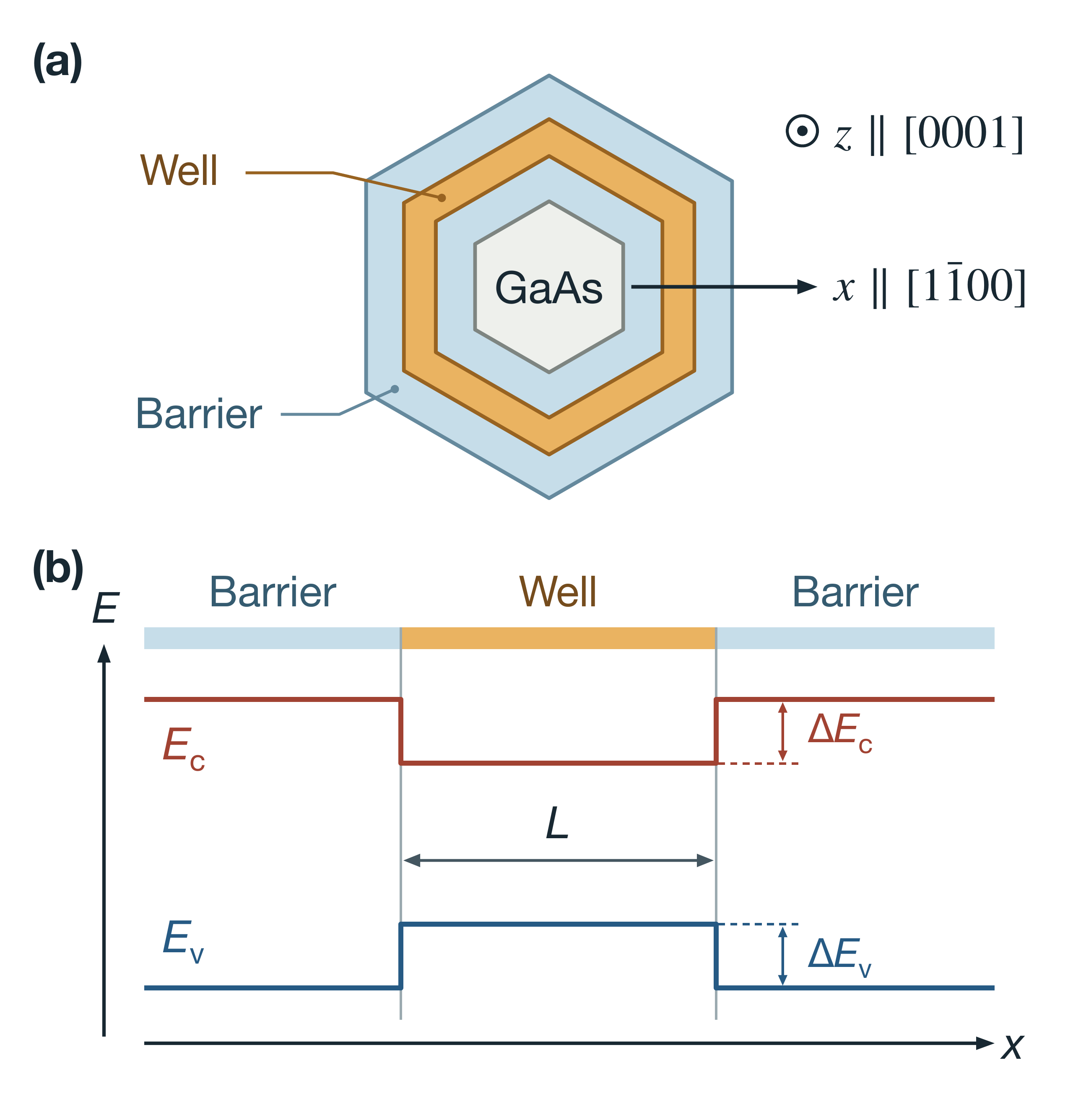} 
\caption{(a) Cross-sectional schematic of the radial quantum-well
structure of Peeters \textit{et al.}~\cite{Peeters2024}, consisting of a SiGe barrier/well/barrier shell around a GaAs core, viewed along the
nanowire axis $z\parallel[0001]$. (b) Type-I band alignment along the
facet-normal growth direction $x\parallel[1\bar{1}00]$ across a well of
width $L$, confining both electrons and holes. Assuming
$\Delta E_c=\Delta E_v=\Delta E_g/2$ yields band offsets of $118$~meV per band edge for Ge/Si$_{0.20}$Ge$_{0.80}$ and $122$~meV for
Si$_{0.10}$Ge$_{0.90}$/Si$_{0.30}$Ge$_{0.70}$.}
\label{fig:barrier_well}
\end{figure}

\begin{figure*}[t]
\includegraphics[width=\textwidth]{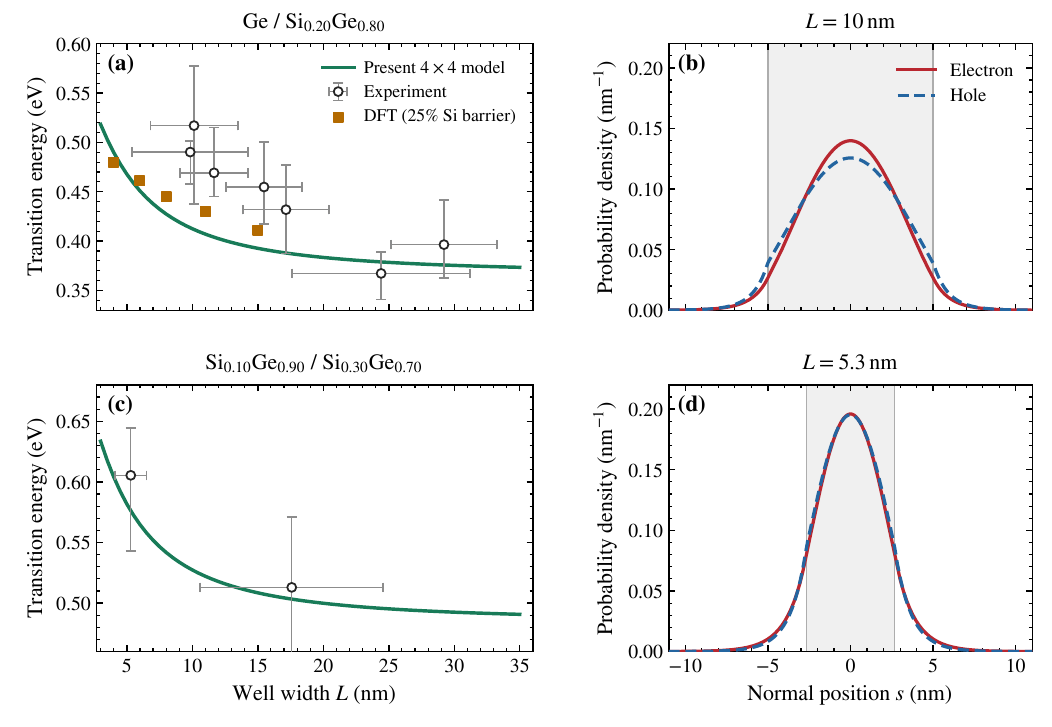}
\caption{Quantum confinement and optical transition energies in hexagonal $\mathrm{SiGe}$ quantum wells. 
(a)~Fundamental transition energy as a function of well width $L$ for $\mathrm{Ge} / \mathrm{Si}_{0.20}\mathrm{Ge}_{0.80}$ quantum wells. The four-band $\mathbf{k}\cdot\mathbf{p}$ model results (solid curve) and the DFT calculations for an ordered $\mathrm{Si}_{0.25}\mathrm{Ge}_{0.75}$ barrier from Peeters \textit{et al.}~\cite{Peeters2024,Bakkers2024QWData} (solid squares) are referenced to the experimental bulk Ge band gap ($0.367$~eV) to facilitate direct comparison with the low-temperature photoluminescence peak energies (open circles). 
(b)~Spatial probability densities of the confined electron (solid red) and hole (dashed blue) states for $L = 10$~nm, with the shaded region marking the well. 
(c)~Transition energies for $\mathrm{Si}_{0.10}\mathrm{Ge}_{0.90} / \mathrm{Si}_{0.30}\mathrm{Ge}_{0.70}$ quantum wells referenced to the experimental bulk $\mathrm{Si}_{0.10}\mathrm{Ge}_{0.90}$ gap ($0.485$~eV), compared with photoluminescence measurements from Ref.~\cite{Peeters2024}. 
(d)~Corresponding electron and hole probability densities for $L = 5.3$~nm.}
\label{fig:quantum_wells}
\end{figure*}

We next evaluate the radiative recombination lifetime for vertical optical transitions between the VB and the CB using the eigenvalues and eigenvectors of the four band $\mathbf{k}\cdot\mathbf{p}$  Hamiltonian of Eq.~\eqref{eq:Ham}. The corresponding velocity operator is $\hat v_j=\hbar^{-1}\partial H/\partial k_j$~\cite{Fettu2023}. Multiplying its matrix element between conduction and valence states by
the free-electron mass $m_0$ gives the effective interband momentum matrix element
\begin{equation}
p_{cv,j}^{\mathrm{eff}}(\mathbf{k}) = \frac{m_0}{\hbar} \left\langle u_{c\mathbf{k}} \middle| \frac{\partial H}{\partial k_j} \middle| u_{v\mathbf{k}} \right\rangle, \quad j = x, y, z,
\label{eq:matrix_elements}
\end{equation}
where $|u_{n\mathbf{k}}\rangle$ are the eigenvectors of the parametrized Hamiltonian. The Si concentration ($x_{\mathrm{Si}}$) is suppressed for brevity. This expression retains the momentum dependence of both the eigenstates and the velocity operator, similar to Ref.~\cite{Daligou2023}.
Following Borlido \textit{et al.}~\cite{Borlido2021}, the radiative recombination rate can be expressed as
\begin{equation}
A_{cv\mathbf{k}} = \frac{n_{\mathrm{eff}} e^2 \Delta_{cv\mathbf{k}}}{3\pi \epsilon_0 \hbar^2 m_0^2 c_{\mathrm{vac}}^3} \sum_{j=x,y,z} \left| p_{cv,j}^{\mathrm{eff}}(\mathbf{k}) \right|^2,
\label{eq:emission_rate}
\end{equation}
where $\Delta_{cv\mathbf{k}} = E_{c\mathbf{k}} - E_{v\mathbf{k}}$, $n_{\mathrm{eff}}$ is the effective refractive index, and $c_{\mathrm{vac}}$ is the speed of light in vacuum. Then, the radiative lifetime is evaluated in the Boltzmann approximation as
\begin{equation}
\frac{1}{\tau_{\rm rad}(x_{\mathrm{Si}}, T)}
=
\frac{\displaystyle\sum_{cv}\int d^3k\,
A_{cv\mathbf{k}}\,e^{-\Delta_{cv\mathbf{k}}/(k_{\mathrm{B}}T)}}
{\displaystyle\sum_{cv}\int d^3k\,
e^{-\Delta_{cv\mathbf{k}}/(k_{\mathrm{B}}T)}}.
\label{eq:lifetime}
\end{equation}
Since the Boltzmann factor is quite small away from $\Gamma$ at $T = 300\text{ K}$, we evaluate Eq.~\eqref{eq:lifetime} numerically over $|k_x|, |k_y|, |k_z| \le 0.04\,\text{\AA}^{-1}$ which is the same range we used for our four-band $\mathbf{k}\cdot\mathbf{p}$ model.  
As also noted in Ref.~\cite{Broderick2026}, in unstrained 2H-Ge the carriers occupy states in a close vicinity of the $\Gamma$ point only, and the evaluation of $\tau_{\rm rad}$ requires a very fine $\mathbf{k}$-space grid. 
This is relatively easy using the $\mathbf{k}\cdot\mathbf{p}$ approach 
based on Eqs.~(\ref{eq:Ham}) and (\ref{eq:matrix_elements})-(\ref{eq:lifetime}) and we used a k-space grid of $10^{-3}\text{\AA}^{-1}.$
Figure~\ref{fig:radiative_lifetime} shows the calculated $n_{\mathrm{eff}}\tau_{\rm rad}$ at $T = 300$~K. For pristine 2H-Ge, using the polarization-averaged Kane energy of $1.26$\,meV and oscillator strength $0.0042$, the room-temperature value {$n_{\mathrm{eff}}\tau_{\rm rad}\sim 10^{-4}\,\mathrm{s}$ obtained from our model} agrees closely with earlier calculations~\cite{Rodl2019,Suckert2021}. Using Eq.~\eqref{eq:emission_rate} with the Fermi-Dirac distribution, we
calculate the total radiative recombination rate per unit volume
$R_{\mathrm{rad}}$. Our model also reproduces the decrease in radiative
lifetime $\tau_{\mathrm{rad}}(n)=n/R_{\mathrm{rad}}(n)$ with increasing
carrier density reported by Broderick \textit{et al.}~\cite{Broderick2026}.
For pristine 2H-Ge at $T = 300\,\mathrm{K}$, $\tau_{\mathrm{rad}}$ decreases from $79\,\mathrm{ms}$ at $n = p = 10^{15}\,\mathrm{cm}^{-3}$ to $98\,\mu\mathrm{s}$ at $10^{18}\,\mathrm{cm}^{-3}$, both being in reasonable agreement with Ref.~\cite{Broderick2026}.

Alloying produces a rapid reduction in the radiative lifetime, spanning nearly three orders of magnitude between pristine 2H-Ge and $x_{\mathrm{Si}} = 0.375$. 
In particular, the model captures the strong alloy-induced lifetime drop established by the DFT calculations of  Borlido \textit{et al.}~\cite{Borlido2021}, providing good agreement across the alloy series while remaining analytically tractable for heterostructure modeling. 

Lastly, we calculate carrier confinement in hexagonal $\mathrm{SiGe}$ heterostructures using the four-band ${\mathbf{k}\cdot\mathbf{p}}$ Hamiltonian. We focus on $\mathrm{Ge} / \mathrm{Si}_{0.20}\mathrm{Ge}_{0.80}$ and $\mathrm{Si}_{0.10}\mathrm{Ge}_{0.90} / \mathrm{Si}_{0.30}\mathrm{Ge}_{0.70}$ quantum wells, enabling a direct comparison with the experimental data of Peeters \textit{et al.}~\cite{Peeters2024}. Carrier confinement along the facet normal direction $x \parallel [1\bar{1}00]$ is described by the envelope-function equation~\cite{LuttingerKohn1955,Burt1992}
\begin{equation}
H(-i\partial_x, \mathbf{k}_{\parallel}) \mathbf{F}_n(x) = E_n(\mathbf{k}_{\parallel}) \mathbf{F}_n(x),
\label{eq:qw_envelope}
\end{equation}
where $\mathbf{k}_{\parallel} = (k_y, k_z)$ is the conserved in-plane wavevector and $\mathbf{F}_n(x)$ is the four-component envelope function.
To account for the spatial variation of band parameters across the interface while making sure that Hamiltonian stays Hermitian, we adopt an operator ordering of the Burt-Foreman type rather than conventional symmetrization, which is known to be prone to spurious solutions~\cite{Burt1992,Foreman1993,Foreman1997}. Acting on an envelope $f(x)$, the quadratic and linear terms read as
\begin{equation}
\begin{aligned}
A_{\nu\perp} k_x^2 f(x)
&\longrightarrow
-\frac{d}{dx}\left[
A_{\nu\perp}(x)\frac{df(x)}{dx}
\right], \\
H_{cv}^{(x)} f(x)
&= -iP(x)\frac{df(x)}{dx}, \\
H_{vc}^{(x)} f(x)
&= -i\frac{d}{dx}\left[P(x)f(x)\right],
\end{aligned}
\label{eq:operator_ordering}
\end{equation}
where $\nu=v,c$. This choice ensures $H_{vc}^{(x)} = \bigl(H_{cv}^{(x)}\bigr)^\dagger$, keeping the system strictly Hermitian across the interface. We assume a type-I band alignment for both heterostructures~\cite{Belabbes2022Lineup,Belabbes2025}, dividing the bulk band-gap difference equally between the conduction and valence band edges ($\Delta E_c = \Delta E_v = \Delta E_g / 2$) as it can be seen in Fig.~\ref{fig:barrier_well}. To compare directly with experiment, the calculated confinement shift, $\Delta E(L) = E_{c1}(L) - E_{v1}(L) - E_g^{\mathrm{well}}$, is added to the experimental bulk band gap ($0.367$~eV for Ge and $0.485$~eV for $\mathrm{Si}_{0.10}\mathrm{Ge}_{0.90}$), following Peeters \textit{et al.}~\cite{Peeters2024}. This alignment sets the baseline energy scale, while the width dependence is governed entirely by the confinement model. Strain dependent parameter shifts and excitonic corrections are not included in this work.

Figures~\ref{fig:quantum_wells}(a) and~\ref{fig:quantum_wells}(c) show a clear confinement-induced blueshift as the wells narrow, with the transition energies approaching the adopted optical references for wider wells. The model reproduces the overall experimental trend, although quantitative deviations remain. The first-principles points in Fig.~\ref{fig:quantum_wells}(a) are taken from the DFT calculations of
$\mathrm{Ge}/\mathrm{Si}_{0.25}\mathrm{Ge}_{0.75}$ quantum wells reported by Peeters \textit{et al.}~\cite{Peeters2024}. The plotted values include the $+60$~meV energy shift introduced in that work to match the experimental bulk 2H-Ge band gap.
Figures~\ref{fig:quantum_wells}(b) and~\ref{fig:quantum_wells}(d) show the normalized electron and hole ground-state envelope densities, confirming strong carrier localization within the wells. Across all the evaluated well widths, we do not observe spurious solutions in the band gap, which is a common issue in $\mathbf{k}\cdot\mathbf{p}$ heterostructure calculations. This is ensured both by our  parametrization method, which keeps $A_{c\perp} > 0$ and
$A_{v\perp} < 0$ in the $0 \le x_{\mathrm{Si}} \le 0.375$ regime so that the bulk
bands never bend back into the gap at large $\mathbf{k}$~\cite{Bastos2016,Veprek2007}, and by the Burt-Foreman operator ordering in Eq.~\eqref{eq:operator_ordering}, which avoids unphysical interface states~\cite{Foreman1993,Foreman1997,Burt1992}.

\section{Spin Properties}
\label{sec:properties}

\subsection{Optical spin selection rules}
\label{subsec:spin_selection}

After showing that the four-band model captures the trends in radiative lifetimes and quantum confinement, we next study optical spin orientation and band edge $g$-factors using \textsc{vasp2kp}~\cite{Zhang2023}. Optical orientation uses light helicity to initialize carrier
spins~\cite{Nastos2007}. We consider circularly polarized light propagating
along $z\parallel c$, with its electric field rotating in the basal plane. For polarization vectors $\mathbf{e}_{\pm}=(\hat{\mathbf{x}}\pm i\hat{\mathbf{y}})/\sqrt{2}$, the transition matrices between the upper valence and lowest conduction doublets at $\Gamma$ are
\begin{equation}
 [\mathcal{M}_{\pm}]_{ab}
 =\frac{1}{\sqrt{2}}
 \left\langle u_{c,a}\left|
 \hat{\pi}_x\pm i\hat{\pi}_y
 \right|u_{v,b}\right\rangle,
 \qquad a,b=1,2.
 \label{eq:spin_circular_matrix}
\end{equation}
The complex momentum and spin matrices are extracted from the SOC eigenstates using \textsc{vasp2kp}. Following the density-matrix formulation of optical spin injection from Nastos \textit{et al.}~\cite{Nastos2007, Nastos2008}, assuming equally occupied initial valence states and an empty conduction band, the normalized injected-electron density matrix and spin polarization can be written as ($j=x,y,z$)
\begin{equation}
 \begin{aligned}
 \rho_c^{(\pm)}
 &=\frac{\mathcal{M}_{\pm}\mathcal{M}_{\pm}^{\dagger}}
 {\operatorname{Tr}[
 \mathcal{M}_{\pm}\mathcal{M}_{\pm}^{\dagger}]},
&
\mathcal{P}_j^{(\pm)}
 =\frac{2}{\hbar}\operatorname{Tr}
 [\rho_c^{(\pm)}S_{c,j}],
 \end{aligned}
 \label{eq:spin_injection}
\end{equation}
where $[S_{c,j}]_{aa'}=
\langle u_{c,a}|\hat{S}_j|u_{c,a'}\rangle$.

At the $\Gamma$ point, opposite circular polarizations selectively excite distinct states of the conduction pair according to the interband coupling structure of Eq~\eqref{eq:Ham}. While the magnitude of the Kane parameter $P$ dictates the overall optical transition strength, it cancels out of the normalized spin polarization in Eq.~\eqref{eq:spin_injection}.
Averaging over the axial, basal, and tilted supercell configurations, our microscopic calculations yield an initial electron spin polarization $|P_z| > 99\%$ for 2H-Ge and $|P_z| > 95\%$ for the 2H-SiGe alloys at the fundamental $\Gamma$-point transition. With the convention above, $\sigma^+$
excitation produces $\mathcal{P}_z<0$, while $\sigma^-$ reverses the spin polarization.
Transverse linear excitation gives essentially zero net polarization.
For comparison, ideal circularly polarized one-photon excitation at the
direct absorption edge of unstrained bulk GaAs and cubic Ge gives
$50\%$ initial electron spin
polarization~\cite{Nastos2008,RiouxSipe2010,Fettu2023}. For wurtzite CdSe, Nastos \textit{et al.}~\cite{Nastos2007} predicted nearly $100\%$ electron spin polarization at the band edge for circularly polarized light propagating along the $c$ axis. Experiments on strained cubic Ge/SiGe quantum wells report circular photoluminescence polarizations of approximately $37\%$ and $85\%$
for transitions involving heavy holes and light holes, respectively~\cite{Pezzoli2012}. Overall, we showed that Si-alloying greatly increases the optical transition strength while preserving a nearly complete spin selectivity in 2H-SiGe alloys at the $\Gamma$ point. 

\subsection{Carrier $g$-factors}
\label{sec:g_factors}

We next calculate the Zeeman response of the conduction and
valence Kramers doublets at $\Gamma$ using
\textsc{vasp2kp}~\cite{Zhang2023}. Their linear Zeeman interaction is
\begin{equation}
 H_{\nu}^{Z}
 =\frac{\mu_B}{\hbar}
 \bigl(g_0\mathbf{S}_{\nu}+\mathbf{L}_{\nu}\bigr)
 \cdot\mathbf{B},
 \qquad \nu=c,v,
 \label{eq:g_zeeman_microscopic}
\end{equation}
where $g_0=2.0023$ denotes the free electron g-factor, $\mathbf{S}_{\nu}$ is the projected physical spin, and $\mathbf{L}_{\nu}$ is the orbital contribution that originates from perturbative coupling to remote bands~\cite{Roth1959,Zhang2023}. Because this term incorporates states outside the minimal four-band basis, the Zeeman response is not governed by the Kane parameter $P$ alone.


The g-factor is defined by the energy splitting $\Delta E_{\nu}=|g_{\nu}|\mu_B B$ of the time-reversed states in magnetic field.
The calculated $g$-factor averages shown in Table~\ref{tab:g_factors} include all axial, basal and tilted supercell configurations with the same ensemble weights as in Sec.~\ref{subsec:hamiltonian_param}, evaluated using \textsc{vasp2kp}. For the lower symmetry basal and tilted supercells where $|g_x| \neq |g_y|$, we use $|g_\perp| = \sqrt{(|g_x|^2 + |g_y|^2)/2}$ (see Sec.~S5 of the Supplemental Material~\cite{supplementary}).
Our \textsc{vasp2kp} calculations give $g_{v,\perp}=0$ for all axial supercells. This follows from the symmetry of the hole wavefunction and can be understood, e.g., following the reasoning in Ref.~\cite{Das2026}. Considering, e.g., a supercell with $C_{3v}$ symmetry, for the $\Gamma_4\oplus\Gamma_5$ valence doublet the $2 \times 2$ 
matrix part of  $H_{v}^{Z}$  transforms according to  $(\Gamma_4 \oplus \Gamma_5)^* \otimes (\Gamma_4 \oplus \Gamma_5) = 2A_1 \oplus 2A_2$. The generic Hamiltonian $H_{\nu}^{Z}$ is composed of the matrix part  times $\mathbf{B}$ bilinear, and carries the product representation of the two constituents. Since $B_z$ transforms as $A_2$ and $B_{x,y}$ transform as $E$, the requirement that $H_{v}^{Z}$ is invariant under symmetry transformations allows only the coupling of $S_z B_z$ type. Regarding the  conduction band, one can show that both  $g_{c, \parallel}$ and $g_{c, \perp}$ can be non-zero. Similar considerations can be made for supercells with $D_{3d}$ and $D_{3h}$ symmetry as well. In the lower symmetry basal and tilted supercells ($C_s$ or $C_1$), broken threefold symmetry permits small finite transverse hole $g$-factors. Overall, ensemble-averaged values $|g_{v,\perp}| \simeq 0.11$-$0.24$ remain more than an order of magnitude smaller than $|g_{v,\parallel}|$.

Table~\ref{tab:g_factors} summarizes the resulting configuration-averaged composition dependence, while the spread of the obtained g-factor values is given in the Supplemental material~\cite{supplementary}. In pristine 2H-Ge, the CBM has $|g_{c,\perp}|\simeq2.02$ and $|g_{c,\parallel}|\simeq0.98$. These values are comparable to those of an individual $L$ valley in cubic Ge, $g_{\perp}\simeq1.93$ and $g_{\parallel}\simeq0.82$, defined
relative to the valley axis~\cite{Baron2003,Giorgioni2016}.
This similarity is consistent with the $L$-derived character
of the lowest conduction band in 2H-Ge~\cite{Rodl2019}.
\begin{table}[t]
  \caption{Configuration-averaged band-edge $g$-factor magnitudes at $\Gamma$. The directions $\parallel$ and $\perp$ refer to the hexagonal axis.}
  \label{tab:g_factors}
  \begin{ruledtabular}
  \begin{tabular}{ccccc}
    & \multicolumn{2}{c}{Conduction band} & \multicolumn{2}{c}{Valence band} \\
    \cline{2-3} \cline{4-5}
    $x_{\mathrm{Si}}$ & $|g_\perp|$ & $|g_\parallel|$ & $|g_\perp|$ & $|g_\parallel|$ \\
    \colrule
    0.000 & 2.016 & 0.983 & 0.000 & 20.998 \\
    0.125 & 1.677 & 0.578 & 0.172 & 11.810 \\
    0.250 & 1.770 & 0.920 & 0.109 &  6.826 \\
    0.375 & 1.853 & 1.229 & 0.242 &  3.792 \\
  \end{tabular}
  \end{ruledtabular}
\end{table}
The VBM pair has a much larger longitudinal
magnitude, $|g_{v,\parallel}|\simeq21.0$, requiring a substantial
orbital contribution. 
With increasing Si content, its average value
decreases to $11.81$, $6.83$, and $3.79$ at
$x_{\mathrm{Si}}=0.125$, $0.25$, and $0.375$, respectively.
Hence, alloying reduces the strength of the hole Zeeman
response while preserving its axial character. The electron $g$-factors exhibit a non-monotonic composition dependence, dipping to $|g_{c,\perp}| \simeq 1.68$ and $|g_{c,\parallel}| \simeq 0.58$ at $x_{\mathrm{Si}} = 0.125$ before increasing to $1.85$ and $1.23$ at $x_{\mathrm{Si}} = 0.375$.

Comparison of optical orientation and $g$-factor results highlights the role of the orbital moment $\mathbf{L}_{\nu}$. Because the conduction-band states retain nearly pure physical spin ($|\mathcal{P}_z| > 95\%$), the spin contribution $g_0\mathbf{S}_c$ alone would yield a longitudinal electron $g$-factor close to the free-electron value of 2.0023. Therefore, both the reduced longitudinal electron values ($|g_{c,\parallel}| \simeq 0.58$--$1.23$) and the large hole response ($|g_{v,\parallel}| \simeq 3.8$--$21$) originate from the orbital contribution $\mathbf{L}_\nu$. This also explains the difference from the $g$-factor values obtained using a ten-band model for pristine 2H-Ge in Ref.~\cite{Pulcu2024}. That model already had a large longitudinal hole $g$-factor ($|g_{v,\parallel}| = 18.2$) through coupling to CB$+1$, while the lowest conduction band was decoupled within the ten-band basis and retained $g_c = g_0 = 2.0023$ in both directions. Including remote band contributions using \textsc{vasp2kp} increases $|g_{v,\parallel}|$ to $21.0$ and lowers $|g_{c,\parallel}|$ to $0.98$, while $|g_{c,\perp}| \simeq 2.02$ changes little.

\section{Conclusions}
\label{sec:conclusions}

In this work, we developed a symmetry-adapted $\mathbf{k}\cdot\mathbf{p}$ Hamiltonian for Ge-rich hexagonal SiGe. The parameterization combines configuration-averaged band gaps, band curvatures, and optical oscillator strengths obtained from first-principles calculations. Fixing the optical oscillator strengths to the values obtained from DFT allows the interband coupling to be determined separately from the remote-band contributions to the band curvature. The resulting model provides a consistent description of the electronic, spin, and optical properties near $\Gamma$, while retaining a compact form suitable for envelope-function calculations.

The constructed $\mathbf{k}\cdot\mathbf{p}$ model captures the room-temperature radiative lifetimes and its dependence on Si alloying, predicted earlier by DFT calculations \cite{Borlido2021}. In Ge and SiGe quantum wells, the four-band $\mathbf{k}\cdot\mathbf{p}$ Hamiltonian describes the confinement-induced blueshift and the overall dependence of the transition energy on well width, while remaining free of spurious bound states. A complete description of the measured emission spectra will require incorporating strain-dependent band parameters, excitonic corrections, and refined band offsets, but the present framework directly tests and confirms the underlying quantum confinement.

Microscopic optical calculations 
predict initial electron spin polarizations exceeding $95\%$ under circular excitation of the fundamental $\Gamma$-point transition for all compositions considered. These results show that the enhanced optical activity of the alloy is compatible with nearly complete spin selectivity at the band edge. In addition, the microscopic  analysis of the Zeeman interaction reveals a strongly anisotropic carrier Zeeman response. In particular, the averaged longitudinal hole $g$-factor magnitude decreases from approximately $21.0$ in pristine 2H-Ge to $3.79$ at $x_{\mathrm{Si}}=0.375$, whereas the electron $g$-factors show a weaker, non-monotonic variation with composition.

Together, the obtained effective $\mathbf{k}\cdot\mathbf{p}$ Hamiltonian provides a practical basis for investigating the interplay of alloy composition, quantum confinement, and optical spin initialization in hexagonal group-IV heterostructures.

\begin{acknowledgments}
We acknowledge financial support from the ONCHIPS project funded by the European Union’s Horizon Europe research and innovation programme under Grant Agreement No.~101080022. We also acknowledge the Digital Government Development and Project Management Ltd.\ for awarding us access to the Komondor HPC facility based in Hungary, as well as the Scientific Compute Cluster of the University of Konstanz
(SCCKN) for providing us access.
\end{acknowledgments}

\onecolumngrid
\begingroup
\raggedbottom

\setlength{\abovedisplayskip}{6pt plus 1pt minus 1pt}
\setlength{\belowdisplayskip}{6pt plus 1pt minus 1pt}
\setlength{\abovedisplayshortskip}{3pt plus 1pt minus 1pt}
\setlength{\belowdisplayshortskip}{3pt plus 1pt minus 1pt}
\setlength{\intextsep}{6pt plus 1pt minus 1pt}

\appendix
\section{Eight-Band $\mathbf{k}\cdot\mathbf{p}$ Hamiltonian}
\label{appx:8band}

\begin{figure}[!htbp]
\centering
\includegraphics[width=\textwidth]{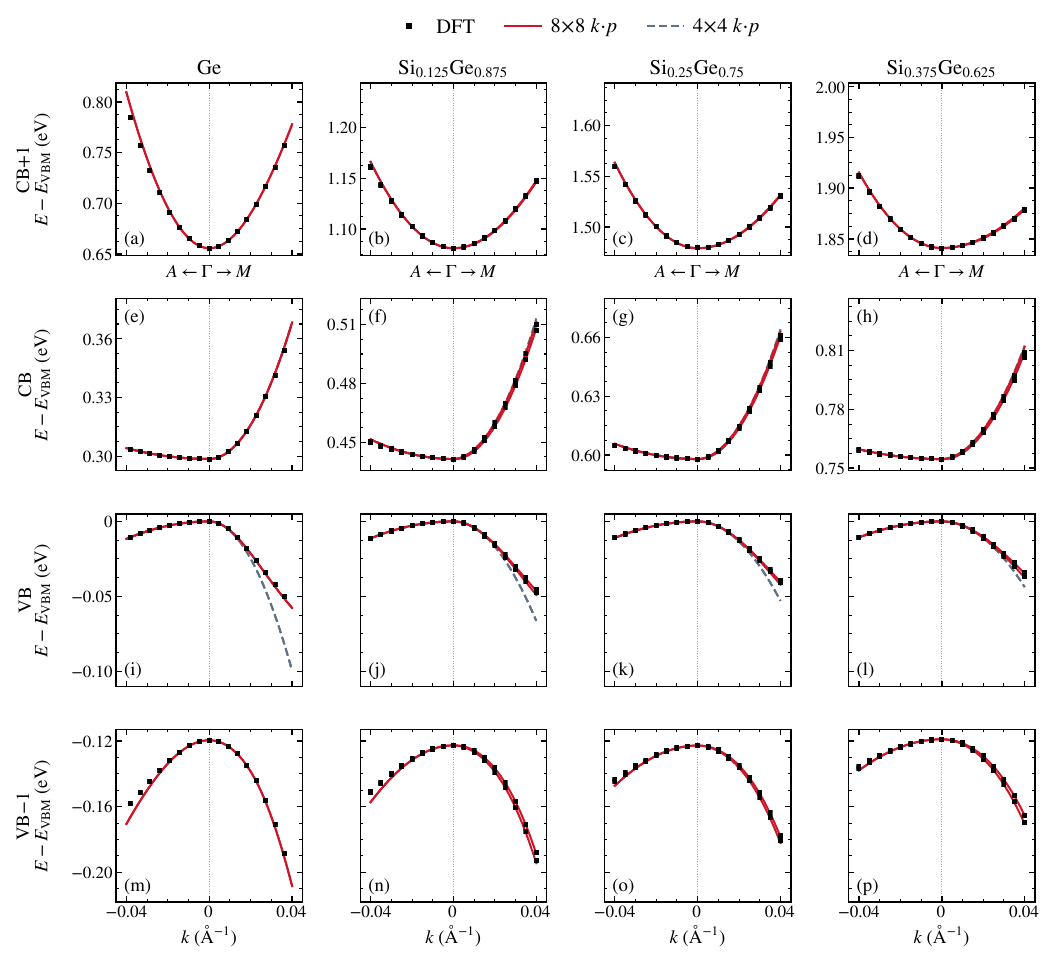}
\caption{Low-energy band dispersions along $A \leftarrow \Gamma \rightarrow M$ ($|\mathbf{k}| \le 0.04\,\text{\AA}^{-1}$) across four alloy compositions (from left to right, $x_{\mathrm{Si}} = 0$, $0.125$, $0.250$, and $0.375$). Rows from top to bottom show the CB$+1$, CB, VB, and VB$-1$. Configuration-averaged DFT data (black squares) are plotted against the eight-band (solid red curves) and four-band (dashed curves) $\mathbf{k}\cdot\mathbf{p}$ calculations. Both branches of each doublet are shown referenced to the valence-band maximum ($E_{\mathrm{VBM}} = 0$) and coincide where degenerate.}
\label{fig:eightband_fig}
\end{figure}

\begin{samepage}
Here we extend the four-band $\mathbf{k}\cdot\mathbf{p}$ Hamiltonian of Eq.~\eqref{eq:Ham} by including VB$-1$ and CB$+1$. Choosing C$_{3v}$ as the point group for the $\mathbf{k}\cdot\mathbf{p}$ model, in the basis (VB$-1$, VB, CB, CB$+1$), the corresponding representations are $(\Gamma_6,\Gamma_4\oplus\Gamma_5,\Gamma_6,\Gamma_6)$. Grouping VB and CB into a single block gives
\begin{equation}
H_{8\times8}=
\begin{pmatrix}
D_1 & C_1 & V_{14}\\[2pt]
C_1^{\dagger} & H_{4\times4}+\Delta H & C_4\\[2pt]
V_{14}^{\dagger} & C_4^{\dagger} & D_4
\end{pmatrix}.
\label{eq:eight}
\end{equation}
\end{samepage}

The blocks have dimensions $2+4+2$, and $H_{4\times4}$ is the Hamiltonian of Eq.~\eqref{eq:Ham}. Using $k_\pm=k_x\pm i k_y$ and $k_\perp^2=k_x^2+k_y^2$, the outer diagonal blocks are
\begin{equation}
D_\nu=
\begin{pmatrix}
\varepsilon_\nu&r_\nu k_-\\
r_\nu k_+&\varepsilon_\nu
\end{pmatrix},
\qquad
\varepsilon_\nu=E_\nu+A_\nu k_\perp^2+B_\nu k_z^2,
\quad \nu=1,4.
\label{eq:diag}
\end{equation}
The middle block uses $E_2=0$, $E_3=E_g$, $r_2=r_v$, and $r_3=r_c$ from the four-band model. Its diagonal correction is $\Delta H=\operatorname{diag}(\Delta_v I_2,\Delta_c I_2)$, where $I_2$ is the $2\times2$ identity.

The couplings between the pairs are
\begin{equation}
C_1=\begin{pmatrix}T_{21}^{\dagger}&V_{13}\end{pmatrix},
\qquad
C_4=\begin{pmatrix}T_{24}\\0\end{pmatrix},
\label{eq:eightband_couplings}
\end{equation}
with
\begin{equation}
\begin{aligned}
T_{21}&=
\begin{pmatrix}
P_{21}k_-&Q_{21}k_-^2\\
Q_{21}k_+^2&P_{21}k_+
\end{pmatrix},
&
T_{24}&=P_{24}
\begin{pmatrix}k_-&0\\0&k_+\end{pmatrix},\\[5pt]
V_{1j}&=
\begin{pmatrix}
iP_{1j}^{\parallel}k_z&P_{1j}^{\perp}k_-\\
P_{1j}^{\perp}k_+&iP_{1j}^{\parallel}k_z
\end{pmatrix},
&&j=3,4.
\end{aligned}
\label{eq:eightband_T}
\end{equation}
All coupling parameters ($P_{21}$, $Q_{21}$, $P_{24}$, $P_{1j}^{\parallel}$, and $P_{1j}^{\perp}$) are real. We neglect the direct coupling between CB and CB$+1$.

\begin{table}[!htbp]
\caption{Eight-band parameters at four Si compositions. The shared coefficients $r_2=r_v$ and $r_3=r_c$ follow Table~\ref{tab:coefficients}. Units are eV for energies, $\mathrm{eV}\,\text{\AA}$ for linear coefficients, and $\mathrm{eV}\,\text{\AA}^2$ for quadratic coefficients and curvatures. Oscillator strengths are dimensionless.}
\label{tab:eight_params}
\centering
\small\setlength{\tabcolsep}{5pt}
\begin{tabular}{lrrrr}
\toprule
$x_{\mathrm{Si}}$    & $0$       & $0.125$    & $0.250$    & $0.375$    \\
\midrule
$E_1$                & $-0.1196$ & $-0.1227$  & $-0.1228$  & $-0.1190$  \\
$E_4$                & $0.6557$  & $1.081$    & $1.479$    & $1.841$    \\
\addlinespace[3pt]
$f_{13,\perp}$       & $0$       & $0.6649$   & $0.6487$   & $0.5604$   \\
$f_{13,\parallel}$   & $0$       & $0.2487$   & $0.1446$   & $0.08357$  \\
$f_{14,\perp}$       & $8.268$   & $3.746$    & $2.957$    & $2.144$    \\
$f_{14,\parallel}$   & $7.674$   & $2.641$    & $1.889$    & $1.309$    \\
$f_{24,\perp}$       & $12.86$   & $5.070$    & $3.696$    & $2.557$    \\
\addlinespace[3pt]
$\alpha_{1\perp}$     & $-43.36$  & $-35.37$   & $-30.76$   & $-26.84$   \\
$\alpha_{1\parallel}$ & $-36.99$  & $-22.49$   & $-15.75$   & $-12.03$   \\
$\alpha_{4\perp}$     & $90.38$   & $44.07$    & $34.10$    & $24.84$    \\
$\alpha_{4\parallel}$ & $101.2$   & $53.99$    & $53.09$    & $46.71$    \\
\addlinespace[3pt]
$r_1$                & $0$       & $-0.04180$ & $-0.02699$ & $-0.02938$ \\
$r_4$                & $0$       & $0.02016$  & $0.01373$  & $0.02003$  \\
\addlinespace[3pt]
$P_{21}$             & $0$       & $-0.06239$ & $-0.04653$ & $-0.08508$ \\
$Q_{21}$             & $-3.871$  & $-10.50$   & $-8.230$   & $-7.873$   \\
\bottomrule
\end{tabular}
\end{table}

The remaining optical couplings are obtained from Table~\ref{tab:eight_params} as
\begin{equation}
\begin{aligned}
P_{1j}^{\perp}&=\sqrt{C_0(E_j-E_1)f_{1j,\perp}},\\
P_{1j}^{\parallel}&=(-1)^j\sqrt{C_0(E_j-E_1)f_{1j,\parallel}},
\qquad j=3,4,\\
P_{24}&=\sqrt{C_0E_4f_{24,\perp}}.
\end{aligned}
\label{eq:eightband_optical}
\end{equation}
where $C_0=\hbar^2/(2m_0)$. The oscillator strengths follow the main-text normalization, with $f_{23,\perp}=f_\perp$ and $f_{2j,\parallel}=0$. At intermediate compositions the oscillator strengths are interpolated before the amplitudes are calculated.

\begin{samepage}
The corrections that preserve the four-band curvatures to second order in $\mathbf{k}$ are
\begin{equation}
\begin{aligned}
\Delta_v&=(C_0f_{24,\perp}-\delta)k_\perp^2,
\qquad
\delta=\frac{P_{21}^2}{-E_1},\\
\Delta_c&=-C_0\bigl(f_{13,\perp}k_\perp^2+f_{13,\parallel}k_z^2\bigr).
\end{aligned}
\label{eq:eightband_corrections}
\end{equation}
\end{samepage}
The outer-band diagonal coefficients are reconstructed at each composition as follows.
\begin{equation}
\begin{aligned}
A_1&=\alpha_{1\perp}+C_0(f_{13,\perp}+f_{14,\perp})+\delta,\\
A_4&=\alpha_{4\perp}-C_0(f_{14,\perp}+f_{24,\perp}),\\
B_1&=\alpha_{1\parallel}+C_0(f_{13,\parallel}+f_{14,\parallel}),\\
B_4&=\alpha_{4\parallel}-C_0f_{14,\parallel}.
\end{aligned}
\label{eq:eightband_curvatures}
\end{equation}

Figure~\ref{fig:eightband_fig} shows the resulting dispersions, including the spin splitting of VB$-1$ and VB along $\Gamma$--M in SiGe. We calculate each splitting from the paired eigenvalues, $\Delta_\nu(\mathbf{k})=E_{\nu,+}(\mathbf{k})-E_{\nu,-}(\mathbf{k})$. The $\Gamma_6$ doublets have a leading basal splitting $2|r_\nu|k_\perp$, whereas the basal VB splitting starts at cubic order through interband coupling. Along $\Gamma$--A, the leading VB splitting is $2|r_2k_z|$. Kramers degeneracy is preserved at $\Gamma$, and the bands of 2H-Ge remains spin degenerate due to the presence of inversion and time reversal symmetries.

\par
\clearpage
\endgroup
\twocolumngrid

\bibliography{references}

\clearpage
\noindent\includegraphics[page=1,width=\textwidth]{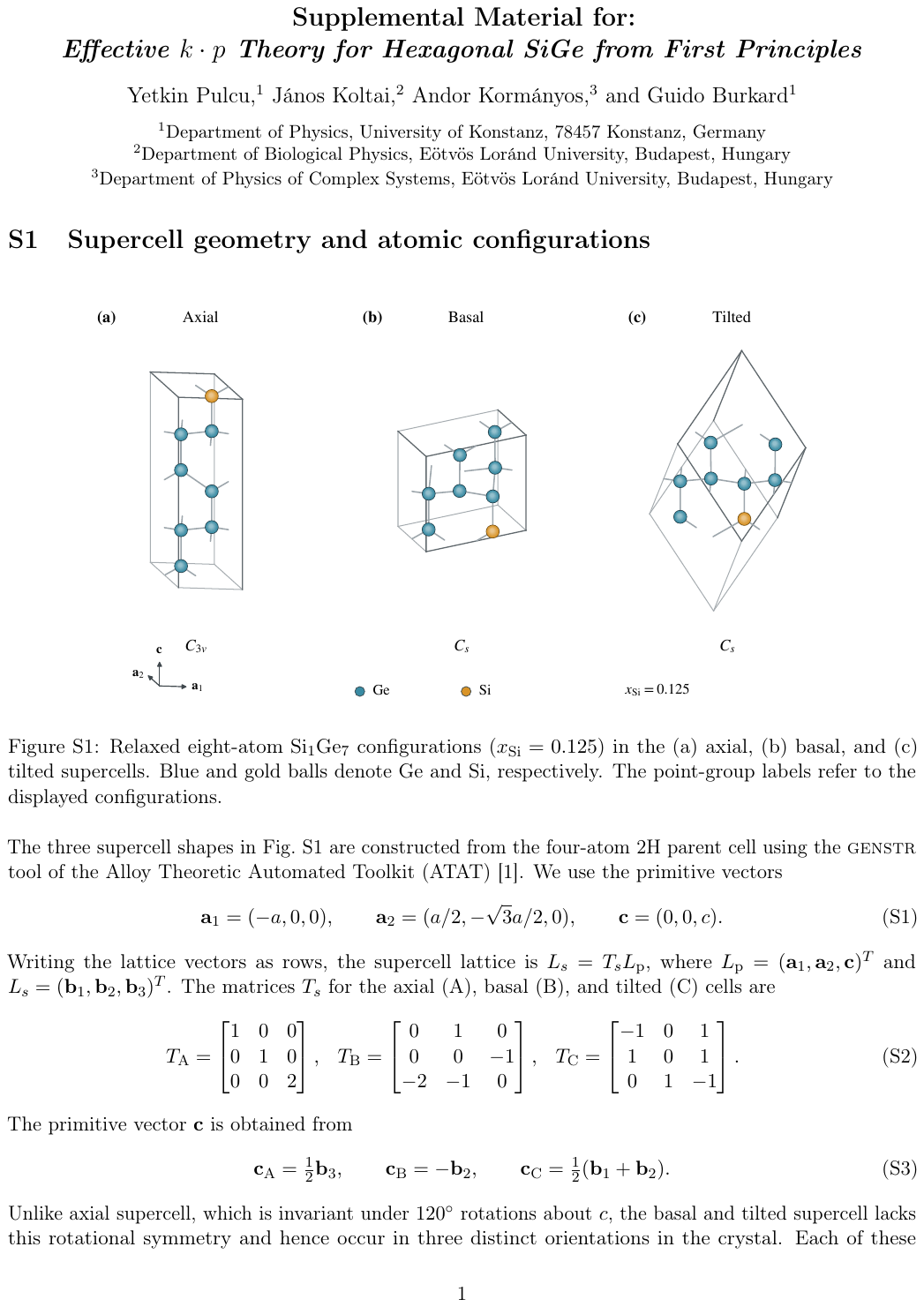}\clearpage
\noindent\includegraphics[page=2,width=\textwidth]{SiGe_SM.pdf}\clearpage
\noindent\includegraphics[page=3,width=\textwidth]{SiGe_SM.pdf}\clearpage
\noindent\includegraphics[page=4,width=\textwidth]{SiGe_SM.pdf}\clearpage
\noindent\includegraphics[page=5,width=\textwidth]{SiGe_SM.pdf}\clearpage
\noindent\includegraphics[page=6,width=\textwidth]{SiGe_SM.pdf}\clearpage
\noindent\includegraphics[page=7,width=\textwidth]{SiGe_SM.pdf}\clearpage

\end{document}


\begin{center}
  {\Large\bfseries Supplemental Material for:}\par
  \vspace{0.35em}
  {\Large\bfseries\itshape \maintitle}\par
  \vspace{1.0em}
  {\large Yetkin Pulcu,$^{1}$ J\'anos Koltai,$^{2}$
  Andor Korm\'anyos,$^{3}$ and Guido Burkard$^{1}$}\par
  \vspace{0.65em}
  {\small
  $^{1}$Department of Physics, University of Konstanz,
  78457 Konstanz, Germany\\
  $^{2}$Department of Biological Physics, E\"otv\"os Lor\'and University,
  Budapest, Hungary\\
  $^{3}$Department of Physics of Complex Systems,
  E\"otv\"os Lor\'and University, Budapest, Hungary}
\end{center}

\section{Supercell geometry and atomic configurations}
\label{sec:supp_supercells}

\begin{figure}[H]
\centering
\includegraphics[width=0.90\linewidth]{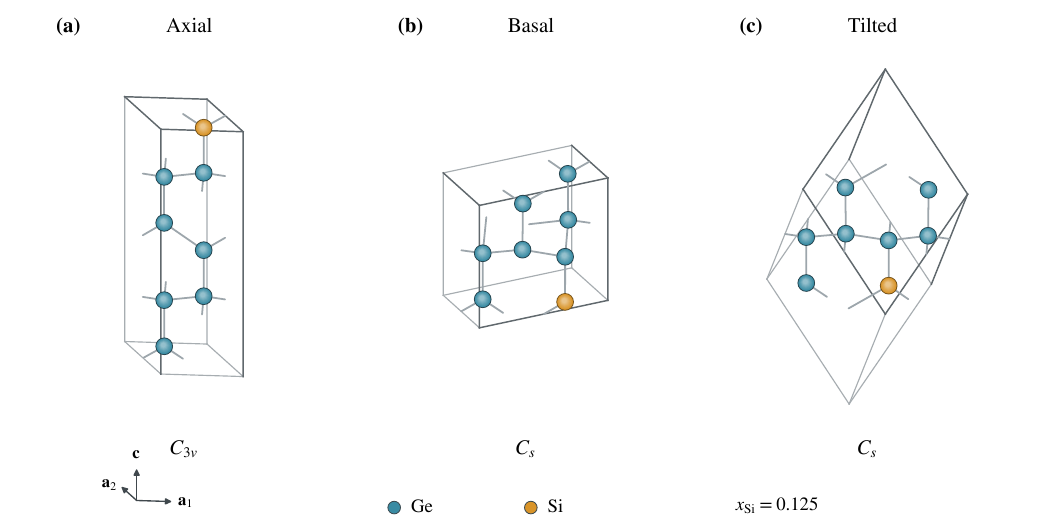}
\caption{Relaxed eight-atom Si$_1$Ge$_7$ configurations
($x_{\mathrm{Si}}=0.125$) in the (a) axial, (b) basal, and (c) tilted
supercells. Blue and gold balls denote Ge and Si, respectively.
The point-group labels refer to the displayed configurations.}
\label{fig:supp_supercells}
\end{figure}

The three supercell shapes in Fig.~\ref{fig:supp_supercells} are
constructed from the four-atom 2H parent cell using the \textsc{genstr} tool of the Alloy Theoretic Automated Toolkit (ATAT)~\cite{vandewalle2002atat}. We use the primitive
vectors
\begin{equation}
\mathbf a_1=(-a,0,0),\qquad
\mathbf a_2=(a/2,-\sqrt{3}a/2,0),\qquad
\mathbf c=(0,0,c).
\end{equation}
Writing the lattice vectors as rows, the supercell lattice is
$L_s=T_sL_{\mathrm p}$, where
$L_{\mathrm p}=(\mathbf a_1,\mathbf a_2,\mathbf c)^T$ and
$L_s=(\mathbf b_1,\mathbf b_2,\mathbf b_3)^T$.
The matrices $T_s$ for the axial (A), basal (B), and tilted (C) cells are
\begin{equation}
\begin{aligned}
T_{\mathrm A}&=
\begin{bmatrix}1&0&0\\0&1&0\\0&0&2\end{bmatrix},
&T_{\mathrm B}&=
\begin{bmatrix}0&1&0\\0&0&-1\\-2&-1&0\end{bmatrix},
&T_{\mathrm C}&=
\begin{bmatrix}-1&0&1\\1&0&1\\0&1&-1\end{bmatrix}.
\end{aligned}
\label{eq:supp_supercell_matrices}
\end{equation}
The primitive vector $\mathbf{c}$ is obtained from
\begin{equation}
\mathbf c_{\mathrm A}=\tfrac12\mathbf b_3,\qquad
\mathbf c_{\mathrm B}=-\mathbf b_2,\qquad
\mathbf c_{\mathrm C}=\tfrac12(\mathbf b_1+\mathbf b_2).
\end{equation}
Unlike axial supercell, which is invariant under $120^\circ$ rotations about $c$, the basal and tilted supercell lacks this rotational symmetry and hence occur in three distinct orientations in the crystal. Each of these two shapes thus occurs three times as often as the axial cell in the ensemble, giving relative weights of $1:3:3$ for the axial, basal, and tilted cells, respectively. Within each shape at fixed Si composition, symmetry-equivalent placements of the Si atoms on the eight sites are grouped and represented by a single configuration. For each configuration $i$, we multiply its supercell orientation count ($1$ for axial, $3$ for basal or tilted) by the number of symmetry equivalent structures in its group, and normalize the resulting weights $w_i$ so that $\sum_i w_i = 1$. At each reference composition $x_{\mathrm{Si}} = n/8$ ($n = 1, 2, 3$), this fixed-stoichiometry ensemble differs from the strict-regular-solution binomial mixture of Ref.~\cite{Borlido2021}, which additionally includes local cluster-composition fluctuations across all eight-atom
stoichiometries ($n = 0\text{--}8$). Across $0 \le x_{\mathrm{Si}} \le 0.375$, our lattice parameters and direct $\Gamma$-point band gaps agree with Ref.~\cite{Borlido2021} within $0.002$~\AA{} and $10$~meV, respectively.

\section{Symmetry Matrices and Basis Transformations}

\begin{table}[htbp]
  \centering
  \caption{The matrix representations of $\Gamma_4 \oplus \Gamma_5$ and $\Gamma_6$ irreps at $\Gamma$ for the generators and time reversal~\cite{Elcoro2017}.}
  \label{tab:symmetry_representations}
  \vspace{0.5ex}
  \renewenvironment{pmatrix}{\begingroup\renewcommand{\arraystretch}{1.15}\left(\begin{matrix}}{\end{matrix}\right)\endgroup}
  \begin{tabular*}{\columnwidth}{@{\extracolsep{\fill}} c c c @{}}
    \hline\hline
    \rule{0pt}{3ex}%
    & $\Gamma_4 \oplus \Gamma_5$ & $\Gamma_6$ \\[1ex]
    \hline
    \rule{0pt}{4ex}%
    $\{C_{3z}|0,0,0\}$ & 
    $\begin{pmatrix} -1 & 0 \\ 0 & -1 \end{pmatrix}$ & 
    $\begin{pmatrix} e^{-\frac{\pi i}{3}} & 0 \\ 0 & e^{\frac{\pi i}{3}} \end{pmatrix}$ \\[2.5ex]
    
    $\{M_x|0,0,0\}$ & 
    $\begin{pmatrix} i & 0 \\ 0 & -i \end{pmatrix}$ & 
    $\begin{pmatrix} 0 & e^{-\frac{2\pi i}{3}} \\ e^{-\frac{\pi i}{3}} & 0 \end{pmatrix}$ \\[2.5ex]
    
    $\{\Theta|0,0,0\}$ & 
    $\begin{pmatrix} 0 & -1 \\ 1 & 0 \end{pmatrix} \mathcal{K}$ & 
    $\begin{pmatrix} 0 & 1 \\ -1 & 0 \end{pmatrix} \mathcal{K}$ \\[1.5ex]
    \hline\hline
  \end{tabular*}
\end{table}

We note that in order to obtain the $\mathbf{k}\cdot\mathbf{p}$ Hamiltonian $H$ in Eq(7) in the main text, we made a constant unitary 
transformation of the basis used by \textsc{vasp2kp}. 
Therefore  $H=U^\dagger H_0U$, where $H_0$ is the Hamiltonian obtained from  \textsc{vasp2kp}  and
\begin{equation}
\begin{gathered}
\label{eq:basis}
U=\operatorname{diag}(U_vS,S), \qquad
S=\operatorname{diag}\!\left(e^{i\pi/6},e^{-i\pi/6}\right),
\\[3pt]
U_v=\frac{1}{\sqrt{2}}
\begin{pmatrix}
e^{i\pi/6} & 1\\
-1 & e^{-i\pi/6}
\end{pmatrix}.
\end{gathered}
\end{equation}
Similarly, for the eight-band Hamiltonian, we use $U_8=\operatorname{diag}(S,U,S)$ in the basis (VB$-1$, VB, CB, CB$+1$), so that the VB and CB has the same basis convention as in the four-band model.

\section{Unfolded Band Structures for Si$_1$Ge$_7$ Supercells}
\label{sec:unfolded}

\begin{figure}[H]
\centering
\includegraphics[width=0.60\linewidth]{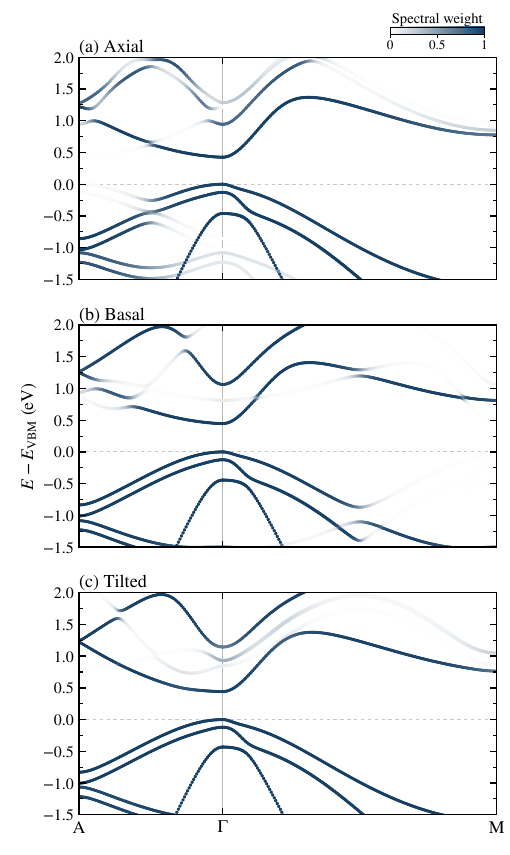}
\caption{DFT band structures with SOC for the (a) axial, (b) basal, and (c) tilted Si$_1$Ge$_7$ supercells, unfolded along $\mathrm{A}$--$\Gamma$--$\mathrm{M}$. The dashed horizontal line in each panel marks the valence-band maximum of that cell, set to zero energy. Darker blue indicates greater unfolded spectral weight.}
\label{fig:unfolded}
\end{figure}

The three supercells in Fig.~\ref{fig:supp_supercells} each contain one Si atom and seven Ge atoms. Because the Brillouin zone depends on the supercell shape, we unfold all three band structures onto the same $\mathrm{A}$--$\Gamma$--$\mathrm{M}$ path of the four-atom primitive cell (Fig.~\ref{fig:unfolded}). Along this path, the valence-band maximum and conduction-band minimum both lie at $\Gamma$ in all three cells.

Because each eight atom supercell doubles the four atom unit cell, states from the unit cell Brillouin zone boundary are folded onto the supercell $\Gamma$ point. In the unfolded spectra of Fig.~\ref{fig:unfolded}, these zone folded states appear as faint branches with small spectral weight, whereas primitive-$\Gamma$-derived band-edge states carry dominant spectral weight (dark blue). An example can already be seen for the tilted structure in Fig.~\ref{fig:unfolded}c between the CB and CB$+1$. Therefore, while extracting the band gap and generalized momentum and spin matrix elements using \textsc{vasp2kp} and unfolding using \textsc{vaspkit} to obtain effective masses, we made sure to select only the states with dominant primitive-$\Gamma$ character at $\Gamma$.

\section{Configuration-averaged properties}
\label{sec:supp_averages}

The oscillator strengths, effective masses, and $g$-factors are configuration-averaged following the supercell classifications detailed in Sec.~\ref{sec:supp_supercells}. All three quantities incorporate the $1:3:3$ supercell orientation ratio alongside the number of symmetry-equivalent atomic arrangements:
\begin{equation}
\overline{f}_{\perp}=\sum_i w_i f_{\perp}^{(i)},\quad
\frac{1}{m_{b,\mu}^{\mathrm{eff}}}=\sum_i\frac{w_i}{m_{b,\mu}^{(i)}},\quad
\overline{|g_{b,\mu}|}=\sum_i w_i |g_{b,\mu}^{(i)}|,
\label{eq:supp_property_averages}
\end{equation}
where $b=e,h$ and $\mu=\perp,\parallel$.

\begin{figure}[H]
\centering
\includegraphics[width=0.72\textwidth]{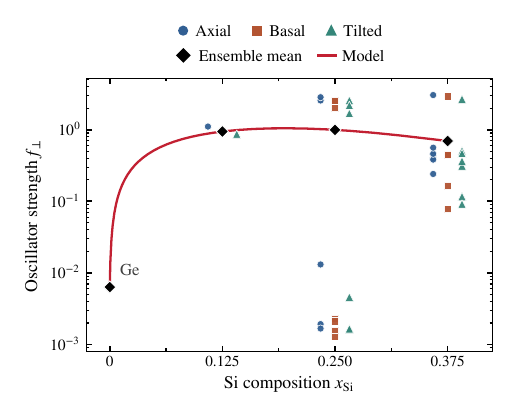}
\caption{Transverse oscillator strengths for the axial, basal, and
tilted configurations. Black diamonds denote configuration-averaged values. The red curve gives the main-text parametrization. Horizontal offset is put to distinguish  overlapping points.}
\label{fig:supp_oscillator}
\end{figure}

The transverse oscillator strength depends strongly on the atomic
configuration in a given supercell, see Fig.~\ref{fig:supp_oscillator}. Despite this variation,
the alloy averages are substantially larger than the pure 2H-Ge value.

\begin{figure}[H]
\centering
\includegraphics[width=0.72\textwidth]{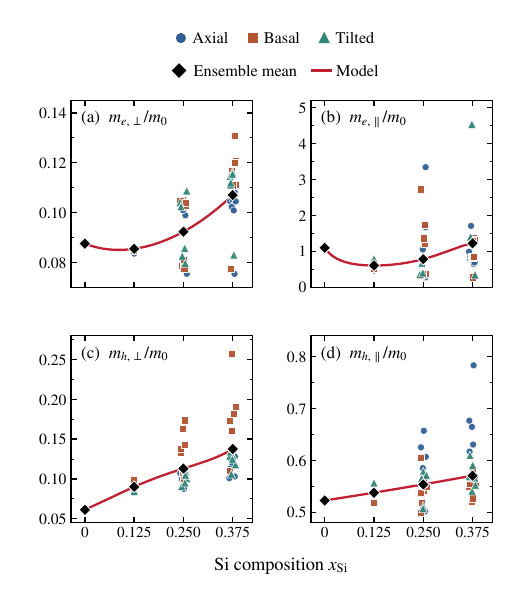}
\caption{Calculated electron and hole effective masses along the in-plane ($\Gamma$--$\mathrm{M}$, $\perp$) and out-of-plane ($\Gamma$--$\mathrm{A}$, $\parallel$) directions calculated for axial, basal, and tilted configurations. Black diamonds denote configuration-averaged values The red curve gives the main-text parametrization. Horizontal offset is put to distinguish  overlapping points.}
\label{fig:supp_masses}
\end{figure}

Among all components, the parallel electron mass $m_{e,\parallel}$ (along the $c$ axis) exhibits the strongest configuration dependence [Fig.~\ref{fig:supp_masses}], driven by the nearly flat conduction-band dispersion in several structures. In contrast, the longitudinal hole mass displays noticeably less scatter across configurations.

The band-edge $g$-factor magnitudes are obtained from the linear Zeeman splittings across all axial, basal and tilted supercells using the same approach as in Sec.~S1. The average longitudinal hole magnitude decreases from $21.00$ in Ge to $3.79$ at $x_{\mathrm{Si}} = 0.375$, whereas the electron averages show a weaker, non-monotonic variation with composition as shown in Fig.~S5. While $|g_{v,\perp}| = 0$ by symmetry for all axial supercells, the lower-symmetry basal and tilted configurations yield small finite transverse hole values ($|g_{v,\perp}| \simeq 0.11$--$0.24$ on average).

\begin{figure}[H]
\centering
\includegraphics[width=0.72\textwidth]{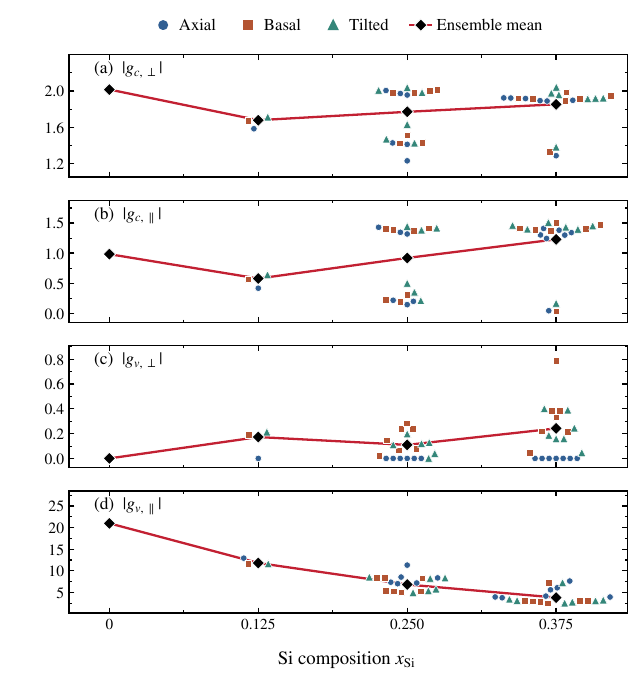}
\caption{The calculated $g$-factor averages shown in Table~II of the main text include all axial, basal and tilted supercell configurations using the same ensemble weights as in Sec.~III~A of the main text.}
\label{fig:supp_g_factors}
\end{figure}

\section{Extracting $g$-factor for basal and tilted supercells}
\label{sec:g_bastilt}

As basal and tilted supercells do not have three-fold rotation symmetry as in the case of either 2H-Ge unit cell or axial supercells, we cannot assign $|g_x|=|g_y|$. Here we give an example of the extraction method  of the  valence band g-factor of the basal $\mathrm{Si}_{0.125}\mathrm{Ge}_{0.875}$ supercell. Using \textsc{vasp2kp}, one can obtain

\begin{equation}
H_v^Z(\mathbf{B}) = \frac{\mu_B}{2}
\begin{pmatrix}
h_{11} & h_{12} \\
h_{12}^* & -h_{11}
\end{pmatrix},
\end{equation}
with $h_{11} = g_3(B_x - \sqrt{3}B_y)$ and $h_{12} = (g_1 - ig_2)(B_x + \tfrac{\sqrt{3}}{3}B_y) + (g_4 - ig_5)B_z$, where $g_1 = 0.1398$, $g_2 = 0.1336$, $g_3 = -0.0730$, $g_4 = -4.0282$ and $g_5 = 10.8758$. Diagonalizing $H_v^Z(\mathbf{B})$ for $\mathbf{B}$ along $x$, $y$ and $z$ gives $|g_x| = 0.207$, $|g_y| = 0.169$ and $|g_z| = |g_\parallel| = 11.598$. To combine the basal and tilted supercells with the axial ones in Eq.~(S5), we define the in-plane $g$-factor as
\begin{equation}
|g_\perp| = \sqrt{\frac{|g_x|^2 + |g_y|^2}{2}},
\end{equation}
which gives $|g_{v,\perp}| = 0.189$.